\documentclass[a4paper,USenglish,cleveref,autoref,thm-restate,numberwithinsect,nolineno]{socg-lipics-v2021}

\usepackage{mathtools}
\usepackage{bm}  
\usepackage{tikz,tikz-3dplot}
\usetikzlibrary{calc}
\usetikzlibrary{arrows.meta,decorations.pathreplacing}
\definecolor{cA}{RGB}{0,114,178}    
\definecolor{cB}{RGB}{230,159,0}    
\definecolor{cC}{RGB}{0,158,115}    
\definecolor{cD}{RGB}{204,121,167}  
\definecolor{accent}{RGB}{213,94,0} 
\definecolor{good}{RGB}{0,0,0}
\definecolor{bad}{RGB}{0,0,0}
\tikzset{
  pt/.style={circle,fill=#1,inner sep=0pt,minimum size=4.2pt},
  gpt/.style={circle,fill=gray!45,inner sep=0pt,minimum size=3pt},
  sol/.style={circle,draw=black,thick,fill=#1,inner sep=0pt,minimum size=6pt},
}

\usepackage{nicefrac}

\newtheorem{problem}[theorem]{Problem}
\crefname{claim}{claim}{claims}

\newcommand*{\Intpos}{\mathbb{Z}_{> 0}}

\newcommand*{\AP}[1]{\ensuremath{#1\textnormal{-AP}}}
\newcommand*{\Coll}[1]{\ensuremath{#1\textnormal{-Coll}}}
\newcommand*{\ColAP}[1]{\ensuremath{\textnormal{Colorful-}#1\textnormal{-AP}}}
\newcommand*{\ap}[2]{\AP{#1}({#2})}
\newcommand*{\coll}[2]{\Coll{#1}({#2})}

\DeclareMathOperator{\lcm}{lcm}

\title{Fine-Grained Complexity of Finding Collinear Points and Arithmetic Progressions} 

\author{Sayan Dutta}{Bocconi University, Milan, Italy \and \url{https://sites.google.com/view/sayan-dutta-homepage/} }{sayan.dutta@phd.unibocconi.it}{https://orcid.org/0009-0007-8010-5679}{}
\author{Adam Polak}{Bocconi University, Milan, Italy \and \url{https://adampolak.github.io/}}{adam.polak@unibocconi.it}{https://orcid.org/0000-0003-4925-774X}{}
\author{Jonas Schmidt}{Bocconi University, Milan, Italy \and \url{https://schmidtjonas.github.io/}}{jonas.schmidt2@phd.unibocconi.it}{https://orcid.org/0000-0002-1115-3868}{}

\authorrunning{S. Dutta, A. Polak, J. Schmidt} 

\Copyright{Sayan Dutta, Adam Polak, Jonas Schmidt} 



\nolinenumbers
\hideLIPIcs

\funding{The work of Sayan Dutta and Adam Polak has been funded by the Italian Ministry of University and Research (MUR) under Ministerial Decree No.~1802 of 21 November 2024 -- FIS 3 Call. CUP J53C25002160001. Legally required funding acknowledgment in Italian: \emph{Finanziato con il contributo del Ministero dell’Università e della ricerca ai sensi del D.D.~n.~1802 del 21/11/2024 -- BANDO FIS 3. CUP J53C25002160001.}}

\begin{document}

\maketitle

\begin{abstract}
For every $k \geq 3$, one can decide in time $O(n^2)$ whether $n$ given points in the plane contain $k$ that are collinear. For $k=3$, the seminal reduction from the 3SUM problem by Gajentaan and Overmars gives a conditional lower bound. Since the recent truly subquadratic, $O(n^{1.998})$-time algorithm for 3SUM, this lower bound is no longer tight, but it still gives us some understanding of the complexity of the problem. For $k \geq 4$ we have no such understanding: to our best knowledge, the true complexity of finding four collinear points can be anything between $\Theta(n)$ and $\Theta(n^2)$, and there are no natural barriers; moreover, it can be the case that finding, say, five collinear points is easier than finding four, but the opposite can also be true.

Another problem with a similar complexity landscape is that of deciding whether a given set of $n$ integers contains an arithmetic progression of length $k$. For $k=3$ this problem is equivalent to 3SUM, but for every $k \geq 4$ we have only an $O(n^2)$-time algorithm and no conditional lower bounds.

In this paper we explain this apparent similarity between the two problems with a fine-grained reduction. We show that, for every $k \geq 3$, if $k$ collinear points can be detected in time $T(n)$ then an arithmetic progression of length $k$ can be detected in time $T(n)\cdot n^{o(1)}$.

Our second result is a truly subquadratic time algorithm for finding three collinear points that works for integer coordinates bounded by $n^c$ for any $c < 3/2$. Our algorithm uses as a black box the subquadratic 3SUM algorithm, and can be seen as a fine-grained reduction in the opposite direction to Gajentaan--Overmars, albeit only in a restricted parameter regime.
To prove our result, we develop a new structure-vs-randomness approach that relies on the Bombieri--Pila bound on the number of integer zeros of algebraic curves.
\end{abstract}

\section{Introduction}

Given $n$ points in the plane, one can decide if any three of them are collinear in time $O(n^2)$~\cite{ChazelleGL83,EdelsbrunnerOS83}. Gajentaan and Overmars~\cite{GajentaanO95} prove that if one can detect a collinear triple in time $T(n)$, then one can solve in time $O(T(n))$ also the 3SUM problem, which asks to find, among $n$ given numbers, three that sum up to zero. For the past three decades, the lack of a truly subquadratic $O(n^{2-\epsilon})$-time algorithm for 3SUM was a barrier preventing us from finding a faster algorithm detecting collinear triples.

Now, after the recent breakthrough~\cite{AlmanVW26}, we have a truly subquadratic, $O(n^{1.998})$-time algorithm for 3SUM. The improvement is not known to transfer directly to the collinearity problem, so the conditional lower bound of Gajentaan and Overmars~\cite{GajentaanO95} is no longer \emph{tight}, but it still gives us \emph{some} understanding of the complexity of the problem.

\subparagraph{Finding $\bm{k \geq 4}$ collinear points.}

The quadratic time algorithms for finding a collinear triple~\cite{ChazelleGL83,EdelsbrunnerOS83} are actually more general and can even find a line with the largest number of points on it.\footnote{These $O(n^2)$-time algorithms might be a little bit complex, but the reader can easily convince themselves that the problem can be solved in time $O(n^2 \log n)$. Indeed, for each candidate $u$ for the outermost point on the line, it suffices to sort the remaining points by the angle of the vector connecting them with $u$ and then look for the largest block of equal angles.} In particular, for every constant $k \geq 3$, the problem of deciding whether $n$ given points in the plane contain $k$ that are collinear (\Coll{k}) can be solved in time $O(n^2)$. Unlike the $k=3$ case, for $k \geq 4$ we have no conditional lower bounds for this problem. We cannot even say if \Coll{(k+1)} is easier or harder than \Coll{k}. Curiously, for $k$ polynomially growing with $n$ faster algorithms exist: already a simple random subsampling speeds up the quadratic algorithm to $\tilde O(n^2/k)$, and the fastest known algorithm runs in time $\tilde O(n^2/k^2 + n)$~\cite{ChenHKX22}.\footnote{We use the $\tilde O$ notation to suppress polylogarithmic factors.} 
The following question remains wide open.

\begin{center}
    \emph{What is the time complexity of \Coll{k}?}
\end{center}

\subparagraph{Finding arithmetic progressions.}

Another problem with a similar complexity landscape is the \AP{k} problem, which asks to decide whether a given set of $n$ integers contains an arithmetic progression of length $k$. For $k=3$, this problem is equivalent to 3SUM~\cite{DudekGS20}, but for every $k \geq 4$ we have no conditional lower bounds and only the trivial $O(n^2)$-time algorithm. The algorithm hinges on the fact that for every possible guess of the first two elements of a \AP{k} the remaining $k-2$ elements are uniquely determined, which is a moral analogue of the fact that, in \Coll{k}, any two points uniquely determine the line where the remaining $k-2$ points must lie.
We also do not know if \AP{(k+1)} is easier or harder than \AP{k}, but we know that it becomes easier when $k$ grows polynomially with $n$, e.g., Erickson~\cite{Erickson99} gave a deterministic $\tilde O(n^2/k)$-time algorithm. A natural question appears:

\begin{center}
\emph{Are these similarities between \Coll{k} and \AP{k} a coincidence,\\ or can we explain them with fine-grained reductions?}
\end{center}

\subsection{Our Results}

We take first steps addressing these questions. We start by reducing \AP{k} to \Coll{k}.

\begin{theorem}\label{thm:main-v2}
    For every constant $k \ge 3$, if \Coll{k} can be solved in time $T(n)$, then \AP{k} can be solved in time $T(n) \cdot n^{o(1)}$. (The reduction is deterministic and combinatorial.)
\end{theorem}

This reduction uses mostly standard tools from fine-grained complexity.
The key ingredient is to filter high-dimensional points with small integer coordinates using a few possible spheres on which they can lie in order to avoid spurious collinearities.
This idea originates from Behrend's construction of dense 3-AP-free sets~\cite{Behrend46}.

As is standard in fine-grained complexity, we work in the word RAM model with $O(\log n)$-bit words, and we assume that the input integers are polynomially bounded in $n$. If one tracks the universe sizes in the proof of Theorem~\ref{thm:main-v2}, one can see that \AP{k} with numbers bounded by $n^c$ reduces to \Coll{k} with coordinates bounded by $n^{4c + o(1)}$. Next we show that, if we allow randomization in the final projection step of our proof, we can even reduce to \Coll{k} with coordinates bounded by $n^{3/2+o(1)}$, \emph{regardless} of the magnitude of the input integers for~\AP{k}.

\begin{theorem}\label{thm:main-small-universe}
    For every constant $k \ge 3$, if \Coll{k} in universe $[n^{\nicefrac{3}{2}+o(1)}]^2$ can be solved in time $T(n)$, then \AP{k} can be solved in time $T(n) \cdot n^{o(1)}$.
    (The reduction is randomized, correct with high probability\footnote{We say \emph{with high probability} to refer to probability at least $1-1/n^C$ for arbitrarily large constant $C$.}, and combinatorial.)
\end{theorem}

This randomized reduction keeps the size of the universe as small as arguably possible. The by-now-standard technique of almost-linear hashing~\cite{BaranDP08,Patrascu10} shows that for 3SUM, as well as for $k$-AP for every $k \ge 3$, one can assume without loss of generality that the input integers are in $[n^3]$.
However, the classical Gajentaan--Overmars reduction~\cite{GajentaanO95} maps each number $a$ to the point $(a, a^3)$, and hence goes to the universe $[n^3] \times [n^9]$ of a much bigger size $n^{12}$.
The reduction from Theorem~\ref{thm:main-small-universe} ends up with the universe $[n^{\nicefrac{3}{2} + o(1)}]^2$ of the seemingly ``correct'' size $n^{3+o(1)}$.

The second main result we present is a reduction from (a restricted parameter regime of) \Coll{3} to 3SUM, i.e., in the opposite direction to Gajentaan--Overmars~\cite{GajentaanO95}. The efficiency of this reduction depends on the size of integer coordinates of the $n$ input points. It is non-trivial only when they are bounded by $n^c$ for $c < 3/2$. In these cases we can combine it with the truly subquadratic (deterministic) 3SUM algorithm~\cite{AlmanVW26}, and get a truly subquadratic (deterministic) algorithm for \Coll{3} (restricted to such small-coordinates inputs).

\begin{restatable}{theorem}{thmmain}\label{thm:3coll}
    If 3SUM can be solved in time $T(n)$, then \Coll{3} in universe $[n^c]^2$ can be solved in time
    \[
        T_{\Coll{3}}(n, [n^c]^2) \le O(n^{\epsilon})\cdot T(n) + n^{2 - \Omega(\epsilon^2 (3/2 - c))}, 
    \]
    for every constant $c \in [1, \nicefrac{3}{2})$, $\epsilon \in (0, 1]$.
    (The reduction is deterministic and combinatorial.)
\end{restatable}

\begin{corollary}\label{cor:main}
    For every constant $c \in [1, \nicefrac{3}{2})$, there is a constant $\delta > 0$ such that \Coll{3} for $n$ points in $[n^c]^2$ can be solved in deterministic time $O(n^{2-\delta})$.
\end{corollary}

Note that for $c < 1$ the answer is trivially always yes.
However, for $c \ge 1$ no improvement was known.
In the past, popular fine-grained hypotheses such as 3SUM commonly had a ``strong'' version, where the size of the universe is restricted to the smallest size that is not easily solvable, e.g., for the Strong 3SUM Hypothesis this was $n^2$~\cite{AmirCLL14,BringmannGK24}.
In this language, we show that an analogous hypothesis for \Coll{3} is false.
See \Cref{fig:landscape} in the technical overview for a summary of what is known for the different universe sizes.

We stress that Theorem~\ref{thm:3coll} does not directly use any techniques or ideas from the recent breakthroughs in fine-grained complexity, such as the subquadratic 3SUM algorithm.
It uses 3SUM as a black box, and could have been found before the breakthrough.

\subsection{Related Work}

\subparagraph{Sparse versus dense $\bm{k}$-AP.}

In this paper we focus on the \AP{k} problem in the universe~$[U]$ with $U=n^{O(1)}$, i.e., the input set of size $n$ is a \emph{sparse} subset of the universe. In contrast, in \cite{DudekFGJKMR26} the complexity of \AP{k} is studied as a function of $U$. \AP{3} (and 3SUM) can be solved in time $O(U \log U)$ using FFT, but for \AP{k} with $k \geq 4$ this approach does not generalize and for a long time the best known running time was $\tilde O(U^2)$. In this setting the hardest case is when $n \approx U$ (as otherwise the $O(n^2)$-time algorithm becomes faster), i.e., the input set is a \emph{dense} subset of the universe.
Among other things, \cite{DudekFGJKMR26} shows that Dense \AP{k} reduces to Dense \AP{(k+1)} (as we already mentioned, there is no known analog of this result for Sparse \AP{k}). Note that Dense \AP{k} trivially reduces to Sparse \AP{k}; combining this with our Theorem~\ref{thm:main-v2} shows that, for every $k \ge 4$, Dense \AP{4} reduces to \Coll{k}. Recently it has been shown \cite{AlmanLPPW26,ChanIMY26,Fischer26b} that Dense \AP{4} admits a truly subquadratic $O(U^{2-\epsilon})$-time algorithm, so the above reduction is no longer tight. However, the new algorithms use algebraic Strassenesque techniques, and the fastest known ``combinatorial'' algorithm for \AP{4} still requires time $\tilde O(U^2)$. Hence, Theorem~\ref{thm:main-v2}, combined with \cite{DudekFGJKMR26}, shows that if one comes up with a truly subquadratic combinatorial algorithm for \Coll{k}, even for only one selected $ k\ge 4$, it would mean a breakthrough for Dense \AP{4}.

\subparagraph{Hardness of geometric problems after the 3SUM breakthrough.}

In light of the truly subquadratic 3SUM algorithm~\cite{AlmanVW26}, it might seem like the hardness of many geometric problems due to Gajentaan and Overmars~\cite{GajentaanO95} is completely gone.
However, Fischer~\cite{Fischer26a} notices that most of these reductions go through the \emph{GeomBase} problem, a geometric version of 3-AP, and still hold under its generalization $k$-GeomBase, a geometric version of $k$-AP, which is not affected by faster 3SUM algorithms.
The most notable exception where this argument does not apply, as pointed out by Fischer, is 3-Coll, and, more generally, $k$-Coll. Our work fills this gap.

\subsection{Organization of the Paper}

We first discuss all technical steps in great detail in the technical overview (\Cref{sec:tech-overview}).
In Section~\ref{sec:prelims} we formally define the problems we study, and recall the notation and basic facts that we use.
The proof of the deterministic \AP{k}-to-\Coll{k} reduction (\Cref{thm:main-v2}) is in Section~\ref{sec:reduction}.
The randomized improvement to the universe size (\Cref{thm:main-small-universe}) appears in \Cref{sec:reduction-small-univ}.
The proof of the small-universe algorithm for 3-Coll (\Cref{thm:3coll}) is split into two sections: in \Cref{sec:3coll}, we prove the reduction assuming our decomposition theorem, which we go on to prove in \Cref{sec:structure}.

\subsection{AI Statement}

We got the main idea behind the reduction from \AP{k} to \Coll{k} from GPT Astra 6. We first asked it to reduce 3SUM to \Coll{4} or find a faster algorithm for \Coll{4}. It failed. When we asked it to continue working, it output a reduction from \AP{4} to \Coll{4}. The algorithm for \Coll{3} in small universe is a result of multiple interactions with several models (GPT Astra 6 and 6.2 and Claude Fable 5.2). We revised these arguments, simplified them, connected to the literature, and tried our best to present them in a way that is easy to understand. The manuscript is entirely human-written. We used GPT Sol 6.1 and Claude Opus 5.5 to draft figures in TikZ. We take full responsibility for the content of the paper.

\section{Technical Overview}\label{sec:tech-overview}

\subsection{Reduction from \texorpdfstring{$\bm{k}$}{k}-AP to \texorpdfstring{$\bm{k}$}{k}-Coll}

In this section we give a concise informal version of our reduction from \AP{k} to \Coll{k}. Admittedly, the full formal version in Section~\ref{sec:reduction} is only five pages long, but we do not want to risk the technicalities there obscuring the main conceptual ideas. We also wish to explain to the reader why the reduction is constructed the way it is.

We focus on the $k=4$ case. On one hand, it is the simplest non-trivial case, because the $k=3$ case is already implied by the Gajentaan--Overmars 3SUM-to-\Coll{3} reduction~\cite{GajentaanO95} combined with the equivalence of 3SUM and \AP{3}~\cite{DudekGS20}. On the other hand, the reduction for $k > 4$ is a straightforward generalization of the one for $k=4$.

\subparagraph*{Color-coding.}
We denote by $A \subseteq \mathbb{Z}$ the set of $n$ integers in which we want to detect a \AP{4}. The first step of the reduction is a routine application of the \emph{color-coding} technique~\cite{AlonYZ95}. We assign to each element $a \in A$ a random \emph{color} $C(a) \in \{1,2,3,4\}$, and from now on we only look for an arithmetic progression $a_1,a_2=a_1+d,a_3=a_1+2d,a_4=a_1+3d$ such that $C(a_1)=1$, $C(a_2)=2$, and so on. If $A$ contains a \AP{4}, it survives such filtering with probability $\frac{1}{4^4}$, and we can repeat the whole algorithm $O(\log n)$ times in order to succeed with high probability. There is a standard way to derandomize this step~\cite{AlonYZ95}, which we discuss in Section~\ref{sec:colorcoding}.

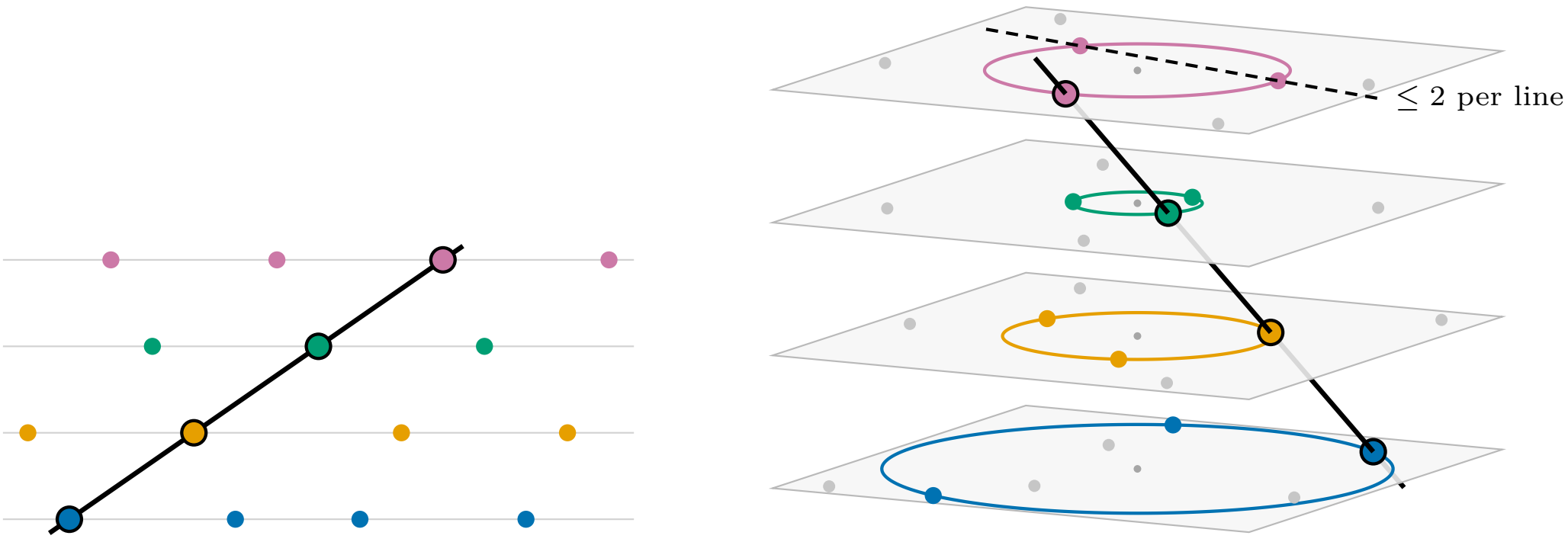
\begin{figure}[t]
\centering
\def\fitbegin{\setbox0=\hbox\bgroup}%
\def\fitend{\egroup\ifdim\wd0>\linewidth\resizebox{\linewidth}{!}{\box0}\else\box0\fi}%
\begin{minipage}[b]{0.43\textwidth}\centering
\fitbegin
\begin{tikzpicture}[x=0.36cm,y=0.75cm]
  \foreach \i in {1,...,4} {
    \draw[gray!35] (-0.6,\i) -- (14.6,\i);
  }
  \draw[good,very thick,shorten <=-6pt,shorten >=-6pt] (1,1) -- (10,4);
  \foreach \x in {5,8,12}    \node[pt=cA] at (\x,1) {};
  \foreach \x in {0,9,13}    \node[pt=cB] at (\x,2) {};
  \foreach \x in {3,11}      \node[pt=cC] at (\x,3) {};
  \foreach \x in {2,6,14}    \node[pt=cD] at (\x,4) {};
  \node[sol=cA] at (1,1) {};  \node[sol=cB] at (4,2) {};
  \node[sol=cC] at (7,3) {};  \node[sol=cD] at (10,4) {};
\end{tikzpicture}%
\fitend
\par\smallskip{\small (a) Naive reduction.}
\end{minipage}\hfill
\begin{minipage}[b]{0.54\textwidth}\centering
\fitbegin
\tdplotsetmaincoords{80}{118}%
\begin{tikzpicture}[tdplot_main_coords,scale=0.78,
    plane/.style={fill=gray!7,fill opacity=0.88,draw=gray!55}]
  \def\h{1.5}
  \def\L{3.0}
  \def\xa{-2.2}\def\ya{1.8}
  \def\xb{-0.9}\def\yb{1.2}
  \def\xc{0.4}\def\yc{0.6}
  \def\xd{1.7}\def\yd{0.0}
  \pgfmathsetmacro\ra{sqrt(\xa*\xa+\ya*\ya)}
  \pgfmathsetmacro\rb{sqrt(\xb*\xb+\yb*\yb)}
  \pgfmathsetmacro\rc{sqrt(\xc*\xc+\yc*\yc)}
  \pgfmathsetmacro\rd{sqrt(\xd*\xd+\yd*\yd)}

  \newcommand{\layer}[6]{%
    \draw[plane] (-\L,-\L,#1) -- (\L,-\L,#1) -- (\L,\L,#1) -- (-\L,\L,#1) -- cycle;
    \fill[gray!70] (0,0,#1) circle (1.2pt);
    \draw[#3,thick] plot[domain=0:360,samples=90,smooth,variable=\t]
         ({#2*cos(\t)},{#2*sin(\t)},#1);
    \foreach \px/\py in {#5} \node[gpt] at (\px,\py,#1) {};
    \foreach \t in {#4} \node[pt=#3] at ({#2*cos(\t)},{#2*sin(\t)},#1) {};
  }

  \draw[good,very thick] ($(\xa,\ya,0)!-0.3!(\xb,\yb,\h)$) -- (\xa,\ya,0);

  \layer{0}{\ra}{cA}{-25,200}{2.6/-2.5,-1.2/-1.0,0.8/2.4,1.5/-0.5}{1}
  \node[sol=cA] at (\xa,\ya,0) {};
  \draw[good,very thick] (\xa,\ya,0) -- (\xb,\yb,\h);

  \layer{\h}{\rb}{cB}{20,250}{2.5/1.7,-2.4/-2.0,0.5/-2.6,-2.5/2.5}{2}
  \node[sol=cB] at (\xb,\yb,\h) {};
  \draw[good,very thick] (\xb,\yb,\h) -- (\xc,\yc,2*\h);

  \layer{2*\h}{\rc}{cC}{150,290}{-2.0/-1.5,2.4/0.6,-1.0/2.5,1.6/-2.3}{3}
  \node[sol=cC] at (\xc,\yc,2*\h) {};
  \draw[good,very thick] (\xc,\yc,2*\h) -- (\xd,\yd,3*\h);

  \layer{3*\h}{\rd}{cD}{95,230}{-2.5/-2.3,2.6/2.4,-0.4/2.7,0.9/-2.7}{4}
  \draw[bad,thick,densely dashed]
     ($({\rd*cos(95)},{\rd*sin(95)},3*\h)!-0.5!({\rd*cos(230)},{\rd*sin(230)},3*\h)$) --
     ($({\rd*cos(95)},{\rd*sin(95)},3*\h)!1.5!({\rd*cos(230)},{\rd*sin(230)},3*\h)$)
     node[pos=0,anchor=west,font=\scriptsize,bad,inner sep=1pt,xshift=3pt]{$\le 2$ per line};
  \node[sol=cD] at (\xd,\yd,3*\h) {};
  \draw[good,very thick] (\xd,\yd,3*\h) -- ($(\xc,\yc,2*\h)!1.3!(\xd,\yd,3*\h)$);
\end{tikzpicture}%
\fitend
\par\smallskip{\small (b) Hyperplanes with filtering spheres.}
\end{minipage}
\caption{From (colorful) \AP{4} to \Coll{4}. (a) The naive reduction: color $i$
on the line $y=i$. Every \AP{4} becomes collinear, but so does
each color class. (b) The fix: color $i$ on the hyperplane $x_{d+1}=i$, but we keep only
points on a guessed sphere $\|\mathbf x\|^2=r_i$. A 
line meets a sphere at most twice, so four collinear points must lie in different hyperplanes and correspond to a \AP{4}.}
\label{fig:naive-and-spheres}
\end{figure}

\subparagraph*{Naive first attempt.}
Now that we have such a \emph{colorful} \AP{4} instance, a natural approach would be to put each color class on a separate horizontal line, i.e., for each number $a \in A$ create a point at $(a,C(a)) \in \mathbb{Z}^2$. Clearly, points $(a_1,1), (a_2,2), (a_3,3), (a_4,4)$ are collinear if and only if $a_1,a_2,a_3,a_4$ forms an arithmetic progression.\footnote{We mention in passing that the problem of finding such points is studied in the literature under the name ($k$-)GeomBase~\cite{GajentaanO95,Fischer26a}, but this is not relevant for our argument.} Unfortunately, an obvious issue with this reduction is that, even if $A$ does not contain a \AP{4}, the constructed set contains many collinear points, namely all points originating from a single color class lie on a single horizontal line, see Figure~\ref{fig:naive-and-spheres}(a). We have tried to fix this reduction by placing each color on a curve that is not straight, e.g., on a parabola, but we have not managed to make it work.

\subparagraph*{Going to high dimension.}
In the end, what turns out to work instead is to place points on (multiple) high-dimensional spheres. To do that, we first need to make a detour to a higher dimension, which allows us to bound the coordinates of the points and iterate over all possible radii of a sphere. We replace each integer $a \in A \subseteq [U]$ with its base-$B$ representation, which we treat as a vector $\mathbf v(a) \in [B]^d$, where $d$ is a parameter to be selected later and $B:=\lceil U^{1/d} \rceil$. Let $V:=\{\mathbf v(a) : a \in A\}$ denote the set of all such vectors.

We generalize the notion of an arithmetic progression from numbers to vectors: we say that $\mathbf v^{(1)},\mathbf v^{(2)},\mathbf v^{(3)},\mathbf v^{(4)} \in [B]^d$ form a \AP{4} if $\mathbf v^{(2)}=\mathbf v^{(1)}+\mathbf d$, $\mathbf v^{(3)}=\mathbf v^{(1)}+2\mathbf d$, and $\mathbf v^{(4)}=\mathbf v^{(1)}+3\mathbf d$, for some non-zero vector $\mathbf d$. We would like an AP in $V$ to correspond to an AP in $A$ and vice-versa. In the former direction this is always true, but in the latter -- not necessarily; this is because of possible carry-overs during addition in the base-$B$ number system. Fortunately, there is a known workaround~\cite{AbboudLW14}, namely, we can ``guess'' the \emph{carry pattern}, separately for each position in the progression, and add it in anticipation to vector representations of numbers from the corresponding color class. The number of possible carry patterns is $(2^d)^3$, which is a constant as long as $d$ is a constant. 

\subparagraph*{Filtering spheres.} Now we can retry the idea from our first naive attempt. We increase the dimension from $d$ to $d+1$, and set the newly created coordinate appended to each vector $\mathbf{v}(a)$ to its color $C(a)$. In other words, each color class is put on a separate (axis-aligned, $d$-dimensional) hyperplane. Again, a \AP{4} in dimension $d$ corresponds to four collinear points in dimension $d+1$, but still not vice versa: even though it is no longer the case that all points from a single color class lie on a single line, still \emph{many} same-color points can be collinear.
To deal with this issue we use the key trick of the entire reduction, which hinges on the fact that (thanks to going to a higher dimension) the coordinates of the points are integers bounded by $O(B)$.
Therefore, the squared Euclidean norm of any point is an integer bounded by $O(dB^2)$. We guess the value of this norm for each of the four points in the solution -- i.e., one guess per color class -- and restrict our attention to points whose norm equals the guess for their color.
Now, points from a single color class lie on a sphere, so at most two such points can lie on a straight line.
The same trick was originally employed by Behrend~\cite{Behrend46} to construct relatively dense integer sets that do not contain any 3-APs.
In our setting, different colors occupy different parallel hyperplanes, so if a straight line goes through more than one hyperplane -- and it has to, in order to meet four points -- it meets at most one point from each hyperplane.
Hence, if four points are collinear, each must be of a different color, so we can finally forget the colors altogether. See Figure~\ref{fig:naive-and-spheres}(b).

\subparagraph*{Back to 2D.}

What remains to be done is to reduce the generalized \Coll{4} problem in arbitrary dimension back to its standard variant on the plane. To this end, all we need is a map $\pi:\mathbb{Z}^d\to\mathbb{Z}^2$ that preserves collinearity, i.e., for every three points $a,b,c$, they are collinear if and only if $\pi(a), \pi(b), \pi(c)$ are collinear. (If collinearity is preserved for triples, it is also preserved for quadruples.) Every \emph{linear} map satisfies the ``only if'' part. It is not hard to see that a random map -- one given by a $2$-by-$d$ matrix whose each entry is selected uniformly and independently at random from some universe $[M]$ -- satisfies the ``if'' part, for a fixed triple, with probability at least $1-O(1/M)$. Choosing $M=\Omega(n^3)$ and union-bounding over all triples gives us a constant success probability. In fact, in \Cref{sec:reduction-small-univ}, we show that this randomized argument even works for $M = \Omega(n^{\nicefrac{3}{2} + o(1)})$. In Section~\ref{sec:mapto2d} we give a simple \emph{deterministic} construction of a linear map with the desired property. That construction hinges on the fact that the input points have bounded integer coordinates.

\subparagraph*{Bookkeeping.}

We lose an $O(\log n)$ factor for color-coding, a $2^{O(d)}$ factor for guessing the carry patterns, and an $O((dB^2)^4)$ factor for guessing the spheres. Recall that $B=O(n^{c/d})$. For every $\epsilon > 0$, we can set $d = \lceil 8c/\epsilon \rceil$ to get an $O(n^\epsilon \log n)$ overhead, which, by the standard argument (see, e.g., \cite[Chapter 16.1]{FlumG06}), implies an $n^{o(1)}$ overhead.

\subsection{Subquadratic Algorithm for Small-Universe 3-Coll}

In this section, we derive an overview of our second main result, the subquadratic reduction from 3-Coll in restricted universe to 3SUM.
On a very high level, the algorithm follows a \emph{structure-vs-randomness} approach:
There is a conceptually simpler part that works on typical, \emph{random-like} instances, which we will discuss first.
The second half of this overview focuses on characterizing and handling the \emph{structure} that obstructs this previous approach.
Some parts follow hopefully intuitive and elementary techniques from fine-grained algorithms; others -- due to the nature of the structure in question, \emph{polynomial curves} -- rely on techniques that are not common to algorithm design.
We aim to present all steps in a simple but convincing way and introduce necessary tools along the way.

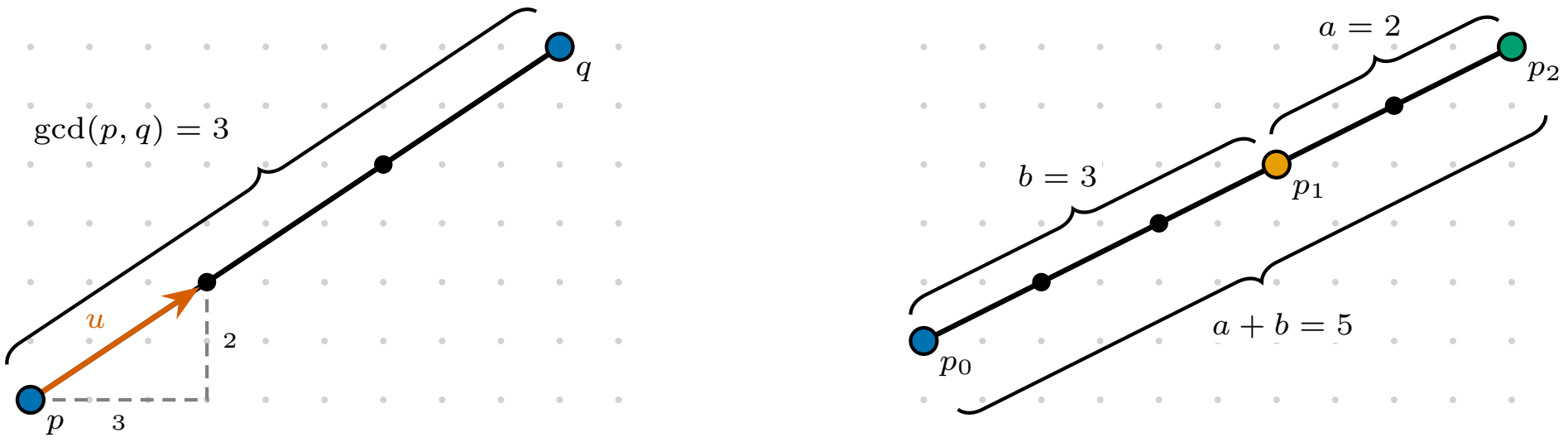
\begin{figure}[t]
\centering
\tikzset{
  gcdbrace/.style={decorate,decoration={brace,amplitude=5pt},thick},
  gcdlbl/.style={font=\scriptsize,fill=white,inner sep=1pt,outer sep=8.5pt},
  gcdgrid/.style={scale=0.47,execute at begin picture={\useasboundingbox (-1.2,0.1) rectangle (11.2,8.3);}},
}
\begin{minipage}[b]{0.47\textwidth}\centering
\begin{tikzpicture}[gcdgrid]
  \foreach \x in {0,...,10} \foreach \y in {1,...,7}
     \fill[gray!35] (\x,\y) circle (1.6pt);
  \draw[densely dashed,thick,gray] (0,1) -- (3,1) -- (3,3);
  \draw[very thick] (0,1) -- (9,7);
  \draw[-{Stealth},very thick,accent,shorten >=2.0pt] (0,1) -- (3,3)
     node[midway,above left=-1pt,font=\scriptsize]{$u$};
  \foreach \x/\y in {3/3,6/5} \node[pt=black] at (\x,\y) {};
  \node[sol=cA] (p) at (0,1) {}; \node[below right,font=\scriptsize] at (p) {$p$};
  \node[sol=cA] (q) at (9,7) {}; \node[below right,font=\scriptsize] at (q) {$q$};
  \node[font=\tiny,below] at (1.5,1) {$3$};
  \node[font=\tiny,right] at (3,2) {$2$};
  \draw[gcdbrace] (-0.4,1.6) -- (8.6,7.6)
     node[midway,anchor=south east,gcdlbl] {$\gcd(p,q)=3$};
\end{tikzpicture}
\par\smallskip{\small (a) Gcd of two points.}
\end{minipage}\hfill
\begin{minipage}[b]{0.51\textwidth}\centering
\begin{tikzpicture}[gcdgrid]
  \foreach \x in {0,...,10} \foreach \y in {1,...,7}
     \fill[gray!35] (\x,\y) circle (1.6pt);
  \draw[very thick] (0,2) -- (10,7);
  \foreach \x/\y in {2/3,4/4,8/6} \node[pt=black] at (\x,\y) {};
  \node[sol=cA] at (0,2)  {}; \node[below right,font=\scriptsize] at (0,2)  {$p_0$};
  \node[sol=cB] at (6,5)  {}; \node[below right,font=\scriptsize] at (6,5)  {$p_1$};
  \node[sol=cC] at (10,7) {}; \node[below right,font=\scriptsize] at (10,7) {$p_2$};
  \draw[gcdbrace] (-0.224,2.447) -- (5.642,5.380)
     node[midway,anchor=296.57,gcdlbl] {$b=3$};
  \draw[gcdbrace] (5.910,5.514) -- (9.776,7.447)
     node[midway,anchor=296.57,gcdlbl] {$a=2$};
  \draw[gcdbrace,decoration={mirror}] (0.581,0.837) -- (10.581,5.837)
     node[midway,anchor=116.57,gcdlbl,outer sep=10.5pt] {$a+b=5$};
\end{tikzpicture}
\par\smallskip{\small (b) Gcds along a collinear triple.}
\end{minipage}
\caption{The gcds and 3SUM reduction.
(a) The gcd of two points is the number of integer points on the line segment through them minus one, or the number of steps along the primitive direction~$u$ of their line.
(b) For a collinear triple $p_0, p_1, p_2$, let $b\coloneqq \gcd(p_0,p_1)$ and $a\coloneqq \gcd(p_1,p_2)$.
Then $a(p_1-p_0)=b(p_2-p_1)$, and if we know $a$ and $b$, testing collinearity becomes $ap_0 + bp_2 = (a+b)p_1$.
For fixed $a,b\in G$, this is a 3SUM instance on the sets $aP_0$, $-(a+b)P_1$ and $bP_2$.}
\label{fig:gcd}
\end{figure}

A key concept in our algorithm is the notion of the $\gcd$ of two points $p, q \in \mathbb{Z}^2$, defined as 
\begin{equation*}
    \gcd(p,q) \coloneqq \gcd(|p_x - q_x|, |p_y - q_y|).
\end{equation*}
Geometrically speaking, $(p-q) / \gcd(p,q)$ is the primitive direction of the line through $p$ and $q$, so $\gcd(p,q)$ equals the number of integer points on the line segment from $p$ to $q$ minus one, see Figure~\ref{fig:gcd}(a).

\subparagraph*{Decomposition into gcd and remainder.}

The first key idea behind our algorithm is that the problem becomes much easier if the gcds of \emph{most} pairs of points stem from a small set (this is the random-like property we want our input set to satisfy).
Formally, assume we are given, in addition to our input set $P \subseteq [n^c]^2$ of size $n$,
\begin{itemize}
    \item a set $G \subseteq [n^c]$ of size $O(n^{0.01})$ of integers, and
    \item a set $E \subseteq P^2$ of size $O(n^{1.99})$ of pairs of points, 
\end{itemize}
such that for all pairs of distinct points $(p,q) \in P^2 \setminus E$ we have $\gcd(p,q) \in G$.
Indeed, this property is satisfied for uniformly random point sets, since the gcds there are most likely to be small and simply choosing $G \coloneqq \{1, \ldots, n^{0.01}\}$ covers enough pairs.\footnote{Two uniformly random points $p,q$ have gcd greater than $n^{0.01}$ with probability $O(n^{-0.01})$ since $\sum_{g > n^{0.01}}\mathrm{Pr}[p \equiv q \bmod g] \le \sum_{g > n^{0.01}} O(g^{-2}) \le O(n^{-0.01})$.
Hence, the expected number of pairs in $E$ is $O(n^{1.99})$.}

This split leaves us with only two types of possible collinear triples: 
Those, where all three pairwise gcds are in $G$, and those where at least one pair is listed in $E$. 
We first discuss how to deal with the latter type.

\subparagraph*{Solutions involving pairs in $\bm{E}$.}
We can deal with collinear triples involving two points listed as a pair in $E$ using standard point-line incidences:
For each line $\ell$ defined by a pair of points in $E$, we need to test if $P$ overlaps with $\ell$ in at least three points.
Fortunately, the well-known Szemer\'edi--Trotter theorem~\cite{SzemerediT83} tells us that the total number of point-line incidences is bounded by
\begin{equation*}
    O(n^{2/3}|E|^{2/3} + n + |E|) = O(n^{2.99 \cdot 2/3}) = O(n^{1.994}).
\end{equation*}
The fastest known algorithm to enumerate them is due to Chan and Zheng~\cite{ChanZ24} and runs in time near-linear in the output size. 
Even before, an algorithm slower by only a subpolynomial factor was known~\cite{Matousek93}. 
Therefore, this type of a solution is simple to detect.

\subparagraph*{Solutions with all gcds in $\bm{G}$.} 
For triples with all three gcds from $G$, we proceed to reduce to 3SUM.
Intuitively, after guessing the gcds $a, b \in G$ of a triple $p_0,p_1,p_2 \in P$, we can replace the usual quadratic collinearity test ($(p_0-p_1) \times (p_1-p_2) = 0$) by the linear equation
\begin{equation*}
    ap_0 + bp_2 = (a+b)p_1,
\end{equation*}
as depicted in Figure~\ref{fig:gcd}(b).

This immediately looks like a 3SUM instance where the three sets $A,B,C$ are scaled by different factors depending only on $a$ and $b$.
Therefore, we can detect such a collinear triple using only one query to 3SUM for each of $|G|^2 = O(n^{0.02})$ choices of $a,b \in G$.

This already concludes the algorithm for the random-like part of the instance. The remaining questions are:
Do such sets $G$ and $E$ always exist? And how to compute them efficiently?
Unfortunately, the answer to the first question is already no.
Inspecting some point sets that do not admit such a decomposition will lead us to the right structure that we need to remove first.

\subparagraph*{Polynomials are structured counterexamples.}

The simplest example that already does not satisfy the previous properties consists of $n$ points on the $x$-axis at positions $1$ to $n$.
Indeed, any point achieves a given gcd with at most two other points, so no small set $G$ can cover most gcds.
However, one might interject that if most input points lie on the same line, this line is easy to detect via random sampling.
A more problematic case is, e.g., if we arrange the points on a parabola: 
$\{(i, i^2): i \in [n]\}$.
This construction leads to exactly the same problem\footnote{Indeed, for $i \ge j$, $\gcd((i, i^2), (j, j^2)) = \gcd(i-j, (i-j)(i+j)) = i-j$ and the gcds are exactly the same as in the line case.}, but is not as easy to ignore.
What saves us is the upper bound on the coordinates.

\subparagraph*{Small universe prevents polynomials.}

Note that by restricting the universe side length to subquadratic, the previous bad case does not exist anymore since at most $n^{c/2}$ parabola points can be in $P$.
But how to ensure that there are no other counterexamples that survive even in a restricted universe? 

For starters, we can convince ourselves that the restriction already allows us to rule out as a counterexample any (irreducible) polynomial curve (the zeros of a bivariate polynomial) that is not a line!
This follows from the celebrated Bombieri--Pila theorem~\cite{BombieriP89}, which bounds the number of integer zeros of a polynomial curve:
\begin{theorem}[Bombieri--Pila~{\cite{BombieriP89}}]\label{thm:bp}
    Let $d \ge 1$. The number of (integer) zeros of every irreducible polynomial $F \in \mathbb{R}[x,y]$ of degree $d$ in $[U]^2$ for $U \in \Intpos$ is
    \begin{equation*}
        \big|\{(x,y) \in [U]^2: F(x,y) = 0\}\big| \le U^{1/d + o(1)}.
    \end{equation*}
\end{theorem}
Note that the theorem should be understood for growing $U$, with the degree of the polynomial fixed. Surprisingly, the bound is independent of the coefficients of $F$, which can even be real and depend on $U$.
The best precise bound known is $(\log U)^{O(d)}U^{1/d}$ due to an improvement of Pila~\cite{Pila96}.
See also the modern and accessible exposition of these results by Bloom and Lichtman~\cite{BloomL25}.
A weaker bound of $O(U^{2/3})$ can also be derived by a classical bound for convex curves due to Jarn\'ik~\cite{Jarnik26}, which has been used for example for graph drawing~\cite{BaranyR06}.
Otherwise, to the best of our knowledge, there are no known applications of Bombieri--Pila in algorithm analysis, it has only been used to derive combinatorial bounds~\cite{EzraS25,Sheffer22}.

The Bombieri--Pila bound immediately tells us that a line is the only polynomial curve that can contain most points from $P \subseteq [n^c]^2$ with $c < 2$.
Pairs of points on any curve with at most $n^{c/2}$ points from $P$ can simply fit into the remainder set $E$.
On the other hand, now we can show that the desired decomposition into $G$ and $E$ must exist:

\subparagraph*{Decomposition exists in small universe.}

To show how to construct $G$ and $E$, we need a few more definitions.
For an integer $v \in \Intpos$, consider the partition of the point set $P$ into $v^2$ many \emph{classes modulo $v$}, defined, for all $i,j \in [v]$, as 
\begin{equation*}
P_{i,j}^{(v)} \ \coloneqq \ \big\{(x,y) \in P\;:\;x \equiv i\bmod v \,\ \text{and} \,\ y \equiv j\bmod v\big\}.
\end{equation*}
Now, call a modulus $v$ \emph{heavy} if there is a class $P_{i,j}^{(v)}$ that contains at least $n^{1-\theta}$ points of $P$ for a small constant $\theta > 0$, i.e., if the partition modulo $v$ is very uneven.
Otherwise, call $v$ \emph{light}.
Notice that two points $p$ and $q$ must be in the same class modulo $\gcd(p,q)$, and, by a standard bound on the number of divisors~\cite[Section~18.1]{HardyW08}, one can show that $p$ and $q$ can only be in the same class modulo $v$ for $n^{o(1)}$ choices of $v \in [n^c]$.

Now we are ready to construct $G$ and $E$:
First, assume without loss of generality that the input contains no line with $n^{0.99}$ points, since such a line is easy to detect\footnote{At least with a simple randomized algorithm. There is also a deterministic algorithm that detects such a line~\cite{GuibasOR96}, but in the final algorithm this case is subsumed by the later, large-gcd case.}.
Then, let $G$ be the set of all heavy moduli in $[n^c]$, and take $E$ to be the set of all pairs of points that lie in the same class modulo some light modulus from $[n^c]$.
For a small enough $\theta$, it is easy to verify that $G$ is small. Indeed, any $g \in G$ already witnesses $n^{2(1-\theta)} \ge n^{2-2\theta}$ pairs in the same class modulo $g$, but the total number of such pairs is only $n^{2+o(1)}$ by the divisor bound.
Hence, the size of $G$ is bounded by $n^{2\theta + o(1)} \le n^{0.01}$.

How do we bound the size of $E$?
We need to bound the number of pairs of points in $P$ whose gcd is light, which we do by contradiction.
By a simple pigeonhole argument, we can always find a small degree polynomial that has both a given set of points as zeros and not too large coefficients.
Consider such a polynomial $F$ with some input points $p_1, \ldots, p_r$ as zeros.
Since integer polynomials respect congruences, any other point $q \in P$ satisfies 
\begin{equation*}
    F(q) \equiv F(p_i) = 0 \pmod{\gcd(q,p_i)},
\end{equation*}
and the least common multiple of all $\gcd(q,p_i)$ divides $F(q)$.
Intuitively, if all of these gcds are light, the least common multiple becomes larger than the maximum value of $F$ in $[n^c]^2$, which only leaves the possibility of $F(q) = 0$.
This way, we can force enough additional zeros of $F$ such that Bombieri--Pila kicks in and shows that $F$ must be a line with many points in $P$, which we assumed does not exist, a contradiction.
This is the most technical step of the analysis and is formalized in \Cref{sec:light-gcd}.

\subparagraph*{Computing $\bm{G}$ and $\bm{E}$ quickly.}

We cannot afford to compute $G$ and $E$ exactly in the way outlined in the previous paragraphs, which would naively take time $n^c \cdot O(n\log n)$.
For this reason, we further restrict the universe exponent to $c < 3/2$, which allows for the following, elementary algorithm:

Separately consider pairs of points $p,q$ with \emph{small gcd} ($\gcd(p,q) \le n^{2c/3} \ll n$) and \emph{large gcd} ($\gcd(p,q) \ge n^{2c/3}$).
For pairs with small gcd, we can afford to list all moduli up to $n^{2c/3}$ and their respective classes and follow the existential proof from above.

For pairs with large gcd, notice that the line through $p$ and $q$ visits $\gcd(p,q) \ge n^{2c/3}$ integer points between $p$ and $q$.
In order for all of this to fit into the universe, the coordinates of the primitive direction vector $u$ of this line must be bounded by $n^c/n^{2c/3} = n^{c/3}$.
Therefore, we can enumerate all such $(n^{c/3})^2 \ll n$ short directions $u$ and points in $P$, which allows us to detect all collinear triples on lines with two points with large gcd in a preprocessing step and ignore them afterwards.

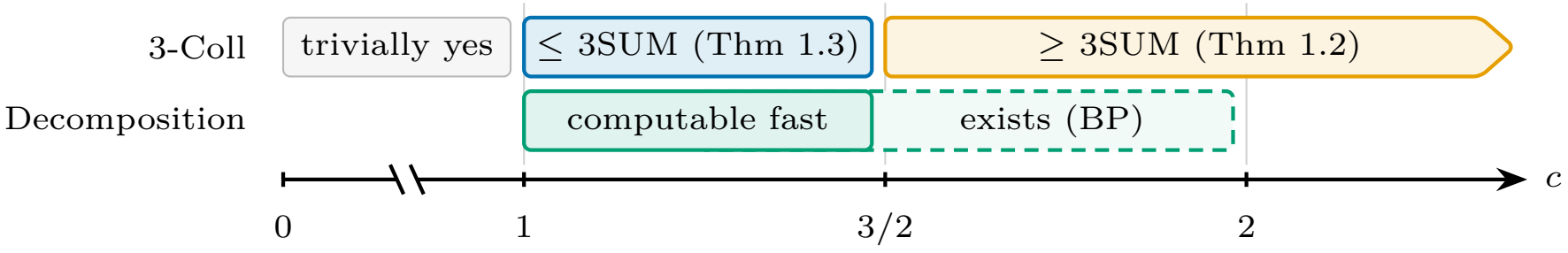
\begin{figure}[t]
\centering
\begin{tikzpicture}[x=1cm,y=0.55cm,
    bar/.style={draw=#1,fill=#1!12,thick,rounded corners=1.5pt},
    rowlbl/.style={font=\scriptsize,anchor=east},
    inlbl/.style={font=\scriptsize},
    axlbl/.style={font=\scriptsize,text height=1.6ex,text depth=0.4ex}]
  \def\cz{0}\def\co{1.8}\def\ch{4.5}\def\ct{7.2}\def\ce{9.2}
  \def\g{0.1}
  \foreach \c in {\co,\ch,\ct}
     \draw[gray!35] (\c,-0.4) -- (\c,-2.6);
  \node[rowlbl] at (-0.15,-1) {\Coll{3}};
  \draw[fill=gray!7,draw=gray!55,rounded corners=1.5pt] (\cz,-1.4) rectangle ({\co-\g},-0.6);
  \node[inlbl] at ({(\cz+\co-\g)/2},-1) {trivially yes};
  \draw[bar=cA] (\co,-1.4) rectangle ({\ch-\g},-0.6);
  \node[inlbl] at ({(\co+\ch-\g)/2},-1) {$\le$ 3SUM (Thm~\ref{thm:3coll})};
  \draw[bar=cB] (\ch,-1.4) -- ({\ce-0.25},-1.4) -- (\ce,-1) -- ({\ce-0.25},-0.6) -- (\ch,-0.6) -- cycle;
  \node[inlbl] at ({(\ch+\ce)/2},-1) {$\ge$ 3SUM (Thm~\ref{thm:main-small-universe})};
  \node[rowlbl] at (-0.15,-2) {Decomposition};
  \fill[cC!5,rounded corners=1.5pt] ({(\co+\ch)/2},-2.4) rectangle ({\ct-\g},-1.6);
  \draw[cC,thick,densely dashed,rounded corners=1.5pt]
     ({(\co+\ch)/2},-1.6) -- ({\ct-\g},-1.6) -- ({\ct-\g},-2.4) -- ({(\co+\ch)/2},-2.4);
  \node[inlbl] at ({(\ch+\ct)/2-\g},-2) {exists (\hyperref[thm:bp]{BP})};
  \draw[bar=cC] (\co,-2.4) rectangle ({\ch-\g},-1.6);
  \node[inlbl] at ({(\co+\ch-\g)/2},-2) {computable fast};
  \draw[thick] (\cz,-2.8) -- (0.85,-2.8);
  \draw[thick] (0.8,-2.6) -- (0.9,-3.0) (0.95,-2.6) -- (1.05,-3.0);
  \draw[-{Stealth},thick] (1.0,-2.8) -- ({\ce+0.1},-2.8) node[right,font=\scriptsize]{$c$};
  \foreach \c/\l in {\cz/0,\co/1,\ch/{3/2},\ct/2}
     \draw[thick] (\c,-2.7) -- (\c,-2.9) node[below,axlbl]{$\l$};
\end{tikzpicture}
\caption{\Coll{3} for $n$ points in the universe $[n^c]^2$.
Below $c=3/2$ it reduces to 3SUM (\Cref{thm:3coll}), and from $c=3/2+o(1)$ on, 3SUM reduces to it (\Cref{thm:main-small-universe}).
The decomposition into few gcds $G$ and few exceptional pairs $E$ exists for $c<2$ by Bombieri--Pila~\cite{BombieriP89} (BP) (assuming no line contains polynomially many points), but we compute it fast only for $c<3/2$. From $c=2$ on, the parabola is a counterexample.}
\label{fig:landscape}
\end{figure}

Overall, we can now compute the decomposition into $G$ and $E$ in truly subquadratic time, concluding our algorithm.
See \Cref{fig:landscape} for a summary of what happens at different universe sizes.

\subparagraph*{Extensions.}

What about generalizations to bigger universe sizes, say, $c \ge 2$? What about faster algorithms for $k$-Coll for $k > 3$?
Extending our approach faces many technical challenges:
For $c \ge 2$, parabolas and higher degree polynomial curves can be present in the input and we need to detect triples that lie on the same curve, or partially on curves and partially in $G$.
Some of these cases have been studied before, but only subquadratic decision trees are known~\cite{AronovES22}.
This would also include the original 3SUM-hard case of cubic curves~\cite{GajentaanO95} that our current algorithm cannot handle.

For $k > 3$, the approach almost works in exactly the same way. 
However in the part where we reduce to 3SUM, we would now have to reduce to a variant of $k$-AP with prescribed step-widths.
To the best of our knowledge, this variant is not known and does not easily reduce to ordinary $k$-AP.

\section{Preliminaries}
\label{sec:prelims}

For $U \in \Intpos$, we write $[U] \coloneqq \{0, \ldots, U-1\}$. 
We sometimes use subscript in big-$O$ notation such as $O_k(n)$ to indicate that $k$ is treated as a constant and $f(k)$ terms are omitted from the inside term.

A (non-trivial) \emph{arithmetic progression of length $k$} is a sequence of $k$ numbers $a_1, \ldots, a_k \in \mathbb{Z}$ such that there is a nonzero $d \in \mathbb{Z}$ with $a_i = a_1 + (i-1)d$ for $i \in \{2, \ldots, k\}$.
If $d = 0$, we call $a_1, \ldots, a_k$ a trivial $k$-AP.
\begin{problem}[\AP{k}]
    We are given a set $A \subseteq [n^c]$ of $n$ numbers for some constant $c > 0$ and need to decide if there are $a_1, \ldots, a_k \in A$ that form a (non-trivial) arithmetic progression.
\end{problem}
We also work with a \emph{colorful} variant of the problem, where each $a_i$ comes from a predesignated set $A_i$. 
\begin{problem}[\ColAP{k}]
    We are given $k$ sets $A_1, \ldots, A_k \subseteq [n^c]$ of $n$ numbers in total for some constant $c > 0$ and need to decide if there are $a_1 \in A_1, \ldots, a_k \in A_k$ that form a (possibly trivial) arithmetic progression.
\end{problem}

We define the problem of finding $k$ collinear points in the 2D plane:
\begin{problem}[\Coll{k}]
    We are given a set of $n$ points $P \subseteq [n^c]^2$ for some constant $c > 0$ and need to decide if there are distinct $p_1, \ldots, p_k \in P$ that are collinear.
\end{problem}

Finally, we define the 3SUM problem.

\begin{problem}[3SUM]
    We are given three lists $A, B, C$ of $n$ integers of absolute value $n^{O(1)}$ and need to decide if there are $a \in A$, $b \in B$, $c \in C$ with $a + b + c = 0$.
\end{problem}

We study all problems in general universe and higher dimensions:
Write $\ap{k}{n, [U]^d}$ to denote the \AP{k} problem with $A \subseteq [U]^d$. We do the same for $\coll{k}{n, [U]^d}$. We also write $T_{\AP{k}}(n,[U]^d)$ to denote the best possible running time for solving the \AP{k} problem in universe $[U]^d$, and similarly for other problems.
In dimensions $d > 2$, we use bold vector notation $\mathbf v = (v_1, \ldots, v_d) \in \mathbb{Z}^d$.

Via simple reductions, 3SUM is known to have the same asymptotic running time as its variant where the input consists of vectors in $\mathbb{Z}^2$ with coordinates of absolute value $n^{O(1)}$ instead of integers~\cite{AbboudLW14,GokajK25}. 
When reducing to 3SUM, we can therefore equivalently reduce to this variant instead.

Finally, we use a standard bound on the number of divisors of any integer.
\begin{theorem}[Divisor bound~{\cite[Section 18.1]{HardyW08}}]\label{thm:div}
    Every positive integer $n \in \Intpos$ has at most $n^{o(1)}$ divisors.
\end{theorem}

\section{Reduction from \texorpdfstring{$\bm{k}$}{k}-AP to \texorpdfstring{$\bm{k}$}{k}-Coll}

\label{sec:reduction}

We split the technical reduction into several, smaller steps to separate the necessary ideas. Most steps by themselves are conceptually simple and already present in the literature for related problems, such as $k$-SUM. The main new step is the jump from arithmetic progressions to collinear points by enumerating high-dimensional spheres, which happens in \Cref{sec:colap-to-coll}.

\subsection{Color-Coding for \texorpdfstring{$\bm{k}$}{k}-AP}

\label{sec:colorcoding}

The first step of the proof is a standard application of color-coding, due to~\cite{AlonYZ95}. This turns the \AP{k} problem on one set into a problem on $k$ sets that does not need to distinguish between trivial and non-trivial arithmetic progressions, which makes it easier to work with. This step is easy and common for many problems, we give a full proof for completeness. See, for example,~\cite{DudekGS20} for the same proof for 3-AP and any other 3-variate linear equation.

\begin{lemma}[Color-Coding for \AP{k}]\label{lem:ap-color}
    There is a reduction from \AP{k} in universe $[U]$ to $O_k(\log n)$ instances of \ColAP{k} in universe $[U]$ running in time $O_k(n\log n)$. In other words:
    \begin{equation*}
        T_{\AP{k}}\big(n, [U]\big)\ \le\  O_k(\log n) \cdot T_{\ColAP{k}}\big(n, [U]\big)\ +\ O_{k}(n\log n).
    \end{equation*}
\end{lemma}
\begin{proof}
    Let $\mathcal C$ be a deterministic \emph{$k$-perfect coloring} of $A$. In other words, every $k$-element subset $S$ of $A$ has at least one function that assigns different colors to all elements of $S$, i.e., for all $S\subseteq A$ with $|S|=k$, there exists $C \in \mathcal C$ such that $C|_S$ is injective. 
    For every $C\in \mathcal C$ and every permutation $\sigma$ of $\{1, \ldots, k\}$, we form one colored instance: In this instance, we put each $a \in A$ in the set $A_{\sigma(C(a))}$.

    Correctness of the reduction is immediate: For any original $k$-AP, there is a coloring function that assigns it correctly. On the other hand, the created sets are disjoint meaning any $k$-AP in the colorful instance must be non-trivial.
    A $k$-perfect coloring $\mathcal C$ has $O_k(\log n)$ functions (colorings) and can be constructed in $O_k(n\log n)$ time~\cite{AlonYZ95}.
\end{proof}

\subsection{Reduction to High Dimension}

\label{sec:highdim}

The next step is to reduce the size of the universe by moving to higher dimension.
This is conceptually simple by splitting the bits of each number into groups and enumerating possible carries.
A similar reduction is known for $k$-SUM due to Abboud, Lewi, and Williams~\cite{AbboudLW14}.

\begin{lemma}[Reduction to High Dimension for \ColAP{k}]\label{lem:ap-high-dim}
    Let $d \ge 1$. There is a reduction from \ColAP{k} in universe $[U]$ to $k^{dk}$ instances of \ColAP{k} in universe $[\lceil kU^{1/d}\rceil]^d$ running in time $O_{d,k}(n)$. In other words:
    \begin{equation*}
        T_{\ColAP{k}}\big(n, [U]\big)\ \le\  k^{dk} \cdot T_{\ColAP{k}}\big(n, [\lceil kU^{1/d} \rceil]^d\big)\ +\ O_{d,k}(n).
    \end{equation*}
\end{lemma}
\begin{proof}
    Let $A_1, \ldots, A_k \subseteq [U]$ be the given instance.
    We look at base-$B$ representations for $B \coloneqq \lceil U^{1/d} \rceil$, but allow ``digits'' up to $L \coloneqq k(B-1)$, so that adding up digits of the elements of an arithmetic progression does not cause carries. For $\mathbf x \in \mathbb Z^d$, define
    \begin{equation*}
        E(\mathbf x) \coloneqq \sum_{j=0}^{d-1} x_j B^j,
    \end{equation*}
    and for $a \in [U]$, let
    \begin{equation*}
        R(a) \coloneqq \left\{\mathbf x \in \{0, \ldots, L\}^d :\ E(\mathbf x) = a\right\}
    \end{equation*}
    be the set of all representations of $a$ using digits up to $L$. Since $U \le B^d$, every $a \in [U]$ also has a standard base-$B$ representation, which we denote by $\mathbf v(a) \in [B]^d$.

\subparagraph*{Bounding the number of representations.}
    Before proceeding with the reduction, we give a bound on the size of $R(a)$, namely we claim that $|R(a)| \le k^d$ for every $a \in [U]$.
    To see this, choose the digits of $\mathbf x \in R(a)$ one by one, starting with the least significant one.
    Since $E(\mathbf x) = a$, we need $x_0 \equiv a \pmod B$.
    The set $\{0, \ldots, L\}$ consists of $L + 1 \le kB$ consecutive integers, so there are at most $k$ choices for $x_0$.
    After fixing $x_0$, the remaining digits $x_1, \ldots, x_{d-1}$ must represent the integer $(a - x_0)/B$, so we can repeat the same argument to fully construct $\mathbf x$.
    This proves the size bound and also shows how to enumerate $R(a)$ in time $O_{d,k}(1)$.

    \subparagraph*{Reduction.}
    Fix an arbitrary order on each set $R(a)$. For each $\mathbf s \in \{1, \ldots, k^d\}^k$, let $A_i^{(s_i)}$ be the set containing the $s_i$-th element of $R(a)$ for every $a \in A_i$ (with $|R(a)| \ge s_i$).
    We return every \ColAP{k} instance $A_1^{(s_1)}, \ldots, A_k^{(s_k)}$ created this way.

    Each set $A_i^{(s)}$ contains at most $|A_i|$ points, so the instances keep total size $n$. We return $k^{dk}$ instances, and constructing all of them takes time $O_{d,k}(n)$. Since $L = k(B-1) < k U^{1/d}$, all points lie in the universe $[\lceil k U^{1/d}\rceil]^d$.

    \subparagraph*{Correctness.}
    Suppose $a_1 \in A_1, \ldots, a_k \in A_k$ form a (possibly trivial) arithmetic progression, that is, $a_i = a_1 + (i-1) b$ for some $b \in \mathbb{Z}$.
    We show that there are representations $\mathbf w^{(i)} \in R(a_i)$ that also form an arithmetic progression.
    Without loss of generality assume $0 \le b < U$, and define 
    \begin{equation*}
        \mathbf w^{(i)} \coloneqq \mathbf v(a_1) + (i-1) \cdot \mathbf v(b).
    \end{equation*}
    Then, $E(\mathbf w^{(i)}) = a_i$ by linearity of $E$, and every coordinate of $\mathbf w^{(i)}$ is between $0$ and $(B-1) + (k-1)(B-1) = L$. Thus, $\mathbf w^{(i)} \in R(a_i)$, so $\mathbf w^{(i)} \in A_i^{(s_i)}$ for some $s_i$. Hence, $\mathbf w^{(1)}, \ldots, \mathbf w^{(k)}$ form a solution in the instance returned for $s_1, \ldots, s_k$.

    For the other direction, suppose some returned instance contains a $k$-AP $\mathbf x^{(i)} = \mathbf x^{(1)} + (i-1) \mathbf v \in A_i^{(s_i)}$. By construction, $a_i \coloneqq E(\mathbf x^{(i)}) \in A_i$. Since $E$ is linear, $a_i = E(\mathbf x^{(1)}) + (i-1) E(\mathbf v)$, so $a_1, \ldots, a_k$ form a $k$-AP in the original instance.
\end{proof}

\subsection{From \texorpdfstring{$\bm{k}$}{k}-AP to \texorpdfstring{$\bm{k}$}{k}-Coll in High Dimension by Enumerating Spheres}\label{sec:colap-to-coll}

In small universe, even with high dimension, the jump from arithmetic progressions to collinear points is not too difficult: For the $i$-th element of an arithmetic progression $a_i$, we can enumerate all possible radii of a sphere that has $a_i$ on its boundary.
Every line contains at most 2 points on a sphere.
Therefore, we can restrict the set of points to the boundary of that sphere, ensuring that every solution to $k$-Coll must come from different spheres.

\begin{lemma}[\ColAP{k} to \Coll{k} in High Dimensions]\label{lem:ap-to-coll-high-dim}
    Let $U > k$. There is a reduction from \ColAP{k} in universe $[U]^d$ to $(dU^2)^k$ instances of \Coll{k} in universe $[U]^{d+1}$ running in time $O_{d,k}(nU^{2k})$. In other words:
    \begin{equation*}
        T_{\ColAP{k}}\big(n, [U]^d\big)\ \le\ (dU^2)^k \cdot T_{\Coll{k}}\big(n, [U]^{d+1}\big)\ +\ O_{d,k}(nU^{2k}).
    \end{equation*}
\end{lemma}
\begin{proof}
    Let $A_1,\ldots,A_k\subseteq[U]^d$ denote the \ColAP{k} instance. We want to map these points into a higher dimension in such a way that all points from each color class lie on the same hyperplane. For each $\mathbf x = (x_1,\ldots, x_d) \in A_i$, set
    \begin{equation*}
        \hat{\mathbf x}=(x_1, \ldots, x_d ,i)\in[U]^{d+1},
    \end{equation*}
    using $i < U$.
    
    Now, let $R \coloneqq dU^2$, and note that $\|\mathbf x\|^2_2 < R$.
    For each tuple $\mathbf r \coloneqq (r_1,\ldots,r_k) \in [R]^k$, form the (uncolored) set
    \begin{equation*}
        P_{\mathbf r} \coloneqq \bigcup_{i=1}^k \left\{\hat{\mathbf x} :\ \mathbf x\in A_i,\  \|\mathbf x\|^2 = r_i\right\}.
    \end{equation*}
    We construct each such set $P_{\mathbf r}$ and return it as one of the \Coll{k} instances.

    There are $R^k=(dU^2)^k$ choices of $\mathbf r$, and for each choice, $P_{\mathbf r}$ has size at most $n$ and can be constructed in linear time. The total time to construct is therefore $O_{d,k}(nU^{2k})$. It remains to prove the correctness of the reduction.

    \subparagraph*{Correctness.}
    Suppose there is a colorful $k$-AP in $A_1, \ldots, A_k$; denote it by $\mathbf x^{(1)}, \ldots, \mathbf x^{(k)}$ for $\mathbf x^{(i)} \coloneqq \mathbf x^{(1)} + (i-1) \mathbf v\in A_i$ for some $\mathbf v \in \mathbb{Z}^d$. The corresponding $\hat{\mathbf x}^{(i)}$ values differ by multiples of $(v_1, \ldots v_d,1)$, so they are collinear. Choosing $r_i \coloneqq \|\mathbf x^{(i)}\|^2_2$ places all these lifted points in $P_{\mathbf r}$.

    For the other direction, consider $k$ collinear points in some returned instance $P_{\mathbf r}$.
    If the last coordinate is the same for all $k$ points, the points belong to the same color class, and hence lie on the sphere $\|\mathbf x\|^2_2=r_i$.
    However, since a line meets a sphere in at most two points and $k \ge 3$, this is impossible and the last coordinate must differ among the points.
    Therefore, the line must meet each hyperplane $x_{d+1}=i$ at most once, so the $k$ points occupy all $k$ layers in the construction.
    Since the layers are equidistant, projecting away the last coordinate yields a solution to \ColAP{k}.
\end{proof}

\subsection{Reduction Back to 2D}

\label{sec:mapto2d}

After the main transfer from the previous lemma, the remaining work is conceptually simple: A random projection to 2D already works with good probability. We use a simple and deterministic projection function instead.

\begin{lemma}[Projecting Back to 2D]\label{lem:coll-high-dim-to-2d}
    There is a (deterministic, combinatorial) reduction from ($d$-dimensional) \Coll{k} in universe $[U]^d$ to ($2$-dimensional) \Coll{k} in universe $[U^{O(d)}]^2$. The reduction runs in time $O(nd)$. In other words:
    \begin{equation*}
        T_{\Coll{k}}\big(n, [U]^d\big)\ \le\ T_{\Coll{k}}\big(n, [U^{O(d)}]^2\big)\ +\ O(nd).
    \end{equation*}
\end{lemma}
\begin{proof}
    Let $B \coloneqq 8U^2$. We define a function $\pi : \mathbb{R}^d \to \mathbb{R}^2$ as follows. For a point $\mathbf p = (p_0, \ldots, p_{d-1})$, we define 
    \begin{equation*}
        \pi(\mathbf p) \coloneqq \left( \sum_{i=0}^{d-1} p_i B^i, \sum_{i=0}^{d-1} p_i B^{2i}\right).
    \end{equation*}
    The reduction now simply maps each input point $\mathbf{p}$ to its image $\pi(\mathbf{p})$.

    The function $\pi$ restricted to $[U]^d$ is clearly injective since its first coordinate is just an encoding in base $B \ge U$.
    Similarly, by a simple geometric series argument, we can verify that the resulting coordinates stay in their claimed bounds, that is, $\pi([U]^d) \subseteq [U^{O(d)}]^2$. Indeed, for $\mathbf{p} \in [U]^d$, we have \[\sum_{i=0}^{d-1} p_i B^{2i} \le U \sum_{i=0}^{d-1} B^{2i}\le 2 U B^{2d-2} \le O_d(U^{4d-3}).\]

    \subparagraph*{Correctness.}
    One direction is very easy to show, namely that yes-instances are mapped to yes-instances.
    First, notice that the map $\pi$ is linear, which immediately implies that it preserves collinearity.\footnote{Indeed, $a,b,c \in P$ are collinear if and only if $a-b = \lambda\cdot (b-c)$ for some $\lambda \in \mathbb{R}$. If $a$, $b$, and $c$ are collinear, using linearity, we get
    $ \pi(a) - \pi(b) = \pi(a-b) = \pi\big(\lambda\cdot (b-c)\big) = \lambda\cdot\big(\pi(b)-\pi(c)\big); $
    so $\pi(a)$, $\pi(b)$, $\pi(c)$ are also collinear.}
    Since $\pi$ is also injective, any set of $k$ collinear points in the original instance will be mapped to distinct $k$ collinear points in the new instance. 
    In the remaining proof all we need to show is that no additional collinearity is introduced, that is, the soundness.

    Intuitively, each coordinate $p_i$ of an input point $\mathbf{p}$ adds a vector $v = (p_iB^i, p_iB^{2i})$ of slope $v_2/v_1 = B^i$ to the image $\pi(\mathbf p)$.
    Consequently, the largest nonzero coordinate index $\ell$ roughly determines the slope $\pi(\mathbf p)_2 / \pi(\mathbf p)_1 \approx B^\ell$ and vectors with different such indices must have different slopes.
    On the other hand, for all less significant coordinates $i < \ell$, the slope encodes enough information about $p_i/p_\ell$ to make sure that nonproportional vectors remain nonproportional after applying $\pi$.
    Now, we make this intuition concrete.

    Consider distinct vectors $\mathbf a, \mathbf b, \mathbf c \in [U]^d$ that are not collinear. We aim to show that $\pi(\mathbf a)$, $\pi(\mathbf b)$, and $\pi(\mathbf c)$ are also not collinear. We prove that $\pi(\mathbf a) - \pi(\mathbf b)$ is not proportional to $\pi(\mathbf b) - \pi(\mathbf c)$. Since $\pi$ is linear, we can equivalently consider $\mathbf u \coloneqq \mathbf a - \mathbf b$ and $\mathbf v \coloneqq \mathbf b - \mathbf c$ and show that $\pi(\mathbf u)_1 \pi(\mathbf v)_2 \ne \pi(\mathbf u)_2\pi(\mathbf v)_1$. Note that since $\mathbf a$, $\mathbf b$, and $\mathbf c$ are distinct and $\pi$ is injective, $\mathbf u$ and $\mathbf v$ are nonzero.

    \begin{claim}\label{cl:largest-index}
        Let $\mathbf x,\mathbf y \in [-2U^2, 2U^2]^d \cap \mathbb{Z}^d$ be nonzero vectors with different largest nonzero coordinate indices. Then, \[\pi(\mathbf x)_1\pi(\mathbf y)_2 \ne \pi(\mathbf x)_2\pi(\mathbf y)_1.\]
    \end{claim}
    \begin{claimproof}
        Let $\mathbf v \in [-2U^2, 2U^2]^d \cap \mathbb{Z}^d$ be nonzero, with largest nonzero coordinate index $\ell$.
        Since $v_\ell$ is a nonzero integer, $|v_\ell| \ge 1$, so $|v_i/v_\ell| \le 2U^2 \le B/4$ for every $i < \ell$.
        By the geometric series,
        \[
            \frac{B}{4}\sum_{i=0}^{\ell-1}B^i
            \le \frac{B}{4(B-1)}B^\ell < \frac13 B^\ell.
        \]
        Similarly, we get $\frac{B}{4}\sum_{i=0}^{\ell-1}B^{2i} < B^{2\ell}/3$.
        Dividing both coordinates by $v_\ell$ and applying the triangle inequality gives
        \begin{align*}
            \left|\frac{\pi(\mathbf v)_2}{\pi(\mathbf v)_1}\right|
            &\le \frac{B^{2\ell}+\frac B4\sum_{i=0}^{\ell-1}B^{2i}}
            {B^\ell-\frac B4\sum_{i=0}^{\ell-1}B^i}
             < \frac{(4/3)B^{2\ell}}{(2/3)B^\ell}
             = 2B^\ell,\text{ and}\\
            \left|\frac{\pi(\mathbf v)_2}{\pi(\mathbf v)_1}\right|
            &\ge \frac{B^{2\ell}-\frac B4\sum_{i=0}^{\ell-1}B^{2i}}
            {B^\ell+\frac B4\sum_{i=0}^{\ell-1}B^i}
             > \frac{(2/3)B^{2\ell}}{(4/3)B^\ell}
             = \frac{B^\ell}{2}.
        \end{align*}
        Since $B \ge 4$, the intervals $(B^i/2,2B^i)$ are pairwise disjoint.
        Thus, if $x$ and $y$ have different largest nonzero coordinate indices, then $\pi(\mathbf x)_2/\pi(\mathbf x)_1 \ne \pi(\mathbf y)_2/\pi(\mathbf y)_1$, proving the claim.
    \end{claimproof}

    By \Cref{cl:largest-index}, if $\mathbf u$ and $\mathbf v$ have different largest nonzero coordinate indices, we are done. Therefore assume that $\mathbf u$ and $\mathbf v$ have the same largest nonzero coordinate index $\ell$.
    Consider a new vector $\mathbf w \in [-2U^2, 2U^2]^d \cap \mathbb{Z}^d$, defined by \[\mathbf w \coloneqq u_\ell \mathbf v - v_\ell \mathbf u.\]
    Notice that $\mathbf w$ is nonzero since otherwise we would have $\mathbf u = (u_\ell/v_\ell) \cdot \mathbf v$ and $\mathbf a, \mathbf b, \mathbf c$ would have been collinear.
    Furthermore, $w_\ell = u_\ell v_\ell - v_\ell u_\ell = 0$, so its largest nonzero coordinate index is different. 
    Hence, using \Cref{cl:largest-index} again shows that $\pi(\mathbf u)_1\pi(\mathbf w)_2 \ne \pi(\mathbf u)_2\pi(\mathbf w)_1$. Now, using simple linearity of $\pi$ and that $u_\ell \ne 0$, we can conclude the same for $\pi(\mathbf u)$ and $\pi(\mathbf v)$ by 
    \begin{align*}
        \pi(\mathbf u)_1\pi(\mathbf w)_2 - \pi(u)_2\pi(\mathbf w)_1
          &= \pi(\mathbf u)_1\big(u_\ell \pi(\mathbf v)_2 -v_\ell \pi(\mathbf u)_2\big) - \pi(\mathbf u)_2\big(u_\ell \pi(\mathbf v)_1 -v_\ell \pi(\mathbf u)_1\big)\\
        &= u_\ell \big(\pi(\mathbf u)_1 \pi(\mathbf v)_2 - \pi(\mathbf u)_2 \pi(\mathbf v)_1\big).\qedhere
    \end{align*}
\end{proof}

\subsection{Putting Everything Together}

Finally, we put the previous steps together to verify that chaining them proves \Cref{thm:main-v2}.

\begin{proof}[Proof of \Cref{thm:main-v2}]
    This is a simple chaining of the previous reductions.
    Suppose there is an algorithm for \Coll{k} for every constant universe exponent $c > 0$ running in time $T(n)$.
    Let $d$ be a parameter determined later. We have
    \begin{equation*}
        \renewcommand{\arraystretch}{1.4}
        \begin{array}{r@{\ }r@{\ }c@{\ }l@{\ }c@{\ }r@{}l@{}}
            T_{\AP{k}}\big(n, [n^c]\big) &&&&&&\\
            \text{\scriptsize(\Cref{lem:ap-color})}\qquad\le & O_k(\log n) & \cdot & T_{\ColAP{k}}\big(n, [n^c]\big) & + & O_k(n \log n)&\\
            \text{\scriptsize(\Cref{lem:ap-high-dim})}\qquad\le & O_{d,k}(\log n) & \cdot & T_{\ColAP{k}}\big(n, [k n^{c/d}]^d\big) & + & O_{d,k}(n \log n)&\\
            \text{\scriptsize(\Cref{lem:ap-to-coll-high-dim})}\qquad\le & O_{d,k}(n^{2ck/d} \log n) & \cdot & T_{\Coll{k}}\big(n, [k n^{c/d}]^{d+1}\big) & + & O_{d,k}(n^{1+2ck/d} \log n)&\\
            \text{\scriptsize(\Cref{lem:coll-high-dim-to-2d})}\qquad\le & O_{d,k}(n^{2ck/d} \log n) & \cdot & T_{\Coll{k}}\big(n, [O_{d,k}(n^{O(c)})]^2\big) & + & O_{d,k}(n^{1+2ck/d} \log n)&.
        \end{array}
    \end{equation*}
    
    All factors hidden by the $O_{d,k}$ notation depend only on $d$ and $k$, where $k$ is a constant.
    So they can be upper bounded by $f(d)$ for some (easily computable) strictly increasing function $f$.
    Choose $d = d(n)$ to be the largest integer $d \le \log n$ with $f(d) \le \log n$.
    Since $f$ does not depend on $n$, $d$ goes to infinity as $n$ does.
    Then, the universe has size $n^{O(c)} \log n = n^{O(c)}$ and each instance can be solved in time $T(n)$.
    Furthermore, each factor $O_{d,k}(n^{2ck/d} \log n)$ is at most $n^{2ck/d(n)} \log^2 n = n^{o(1)}$.
    Finally, using $T(n) \ge \Omega(n)$, we can drop the additive term and conclude that
    \begin{equation*}
        T_{\AP{k}}\big(n, [n^c]\big) \le n^{o(1)} \cdot T(n). \qedhere
    \end{equation*}
\end{proof}

\section{Reduction from \texorpdfstring{$\bm k$}{k}-AP to \texorpdfstring{$\bm k$}{k}-Coll in Small Universe}\label{sec:reduction-small-univ}

In this section, we prove \Cref{thm:main-small-universe}.
We replace the deterministic projection of \Cref{lem:coll-high-dim-to-2d} by a random one, which yields a universe of side length only $n^{3/2+o(1)}$.
Intuitively, it makes sense that it is not as easy to prove this step deterministically, since a deterministic projection like the one in \Cref{lem:coll-high-dim-to-2d} makes sure that \emph{every possible triple} in the universe stays either collinear or non-collinear.
Instead, here we can pick the target universe size such that only \emph{all input triples} keep their (non-)collinearity with high probability.
 
\begin{lemma}[Random Projection to 2D]\label{lem:random-projection}
    Let $d, U \le n^{O(1)}$ and $\delta \in (0, 1]$.
    There is a randomized reduction from ($d$-dimensional) \Coll{k} in universe $[U]^d$ to ($2$-dimensional) \Coll{k} in universe $[O(d^2 U^2 n^{3/2+\delta})]^2$.
    It runs in time $O(nd)$ and is correct with probability at least $1 - n^{-2\delta + o(1)}$.
\end{lemma}
\begin{proof}
    Denote the input set by $P \subseteq [U]^d$, and let $M \coloneqq dU \cdot \lceil n^{3/2+\delta} \rceil$. 
    We choose two vectors $\mathbf a, \mathbf b \in [M]^d$ independently and uniformly at random. They define a map $\pi$ that maps each point $\mathbf p \in [U]^d$ to
    \begin{equation*}
        \pi(\mathbf p) \coloneqq (\mathbf a \cdot \mathbf p,\, \mathbf b \cdot \mathbf p) \in [dUM]^2,
    \end{equation*}
    where $\cdot$ denotes the inner product.
    Our reduction projects each point $\mathbf p$ in $P$ to $\pi(\mathbf p)$.

    Since $\pi$ is linear, it preserves collinearity.
    It remains to show that $\pi$ is injective on the input and introduces no additional collinear triple with the claimed probability.
 
    Two distinct input points $\mathbf p, \mathbf q$ have the same image under $\pi$ with probability at most $1/M^2$. Indeed, each of $\mathbf a \cdot (\mathbf p - \mathbf q)$ and $\mathbf b \cdot (\mathbf p - \mathbf q)$ equals zero with probability at most $1/M$.
 
    Now, let $\mathbf p, \mathbf q, \mathbf r \in P$ be a non-collinear triple, which means that $\mathbf u \coloneqq \mathbf q - \mathbf p$ and $\mathbf v \coloneqq \mathbf r - \mathbf p$ are linearly independent.
    We want to bound the probability that $\pi(\mathbf p)$, $\pi(\mathbf q)$, and $\pi(\mathbf r)$ are collinear which happens if and only if $\pi(\mathbf u)$ and $\pi(\mathbf v)$ are linearly dependent.
    This happens if and only if $x_1y_2 = x_2y_1$ for $x \coloneqq (\mathbf a \cdot \mathbf u, \mathbf a \cdot \mathbf v)$ and $y \coloneqq (\mathbf b \cdot \mathbf u, \mathbf b \cdot \mathbf v)$, whose coordinates lie in $\{-S, \ldots, S\}$ for $S \coloneqq dUM$.
    As $\mathbf u$ and $\mathbf v$ are linearly independent, there are $i, j$ such that $(u_i, v_i)$ and $(u_j, v_j)$ are linearly independent.
    Assume for the analysis that all coordinates of $\mathbf a$ and $\mathbf b$ except $a_i, a_j, b_i, b_j$ are already fixed arbitrarily.
    Then $x$ equals $a_i (u_i, v_i) + a_j (u_j, v_j)$ plus a fixed vector, and similarly for $y$, so the $M^4$ choices for $(a_i, a_j, b_i, b_j)$ lead to $M^4$ distinct pairs $(x, y)$ (since $(u_i, v_i)$ and $(u_j, v_j)$ are linearly independent).

    Now, we claim that only $S^{2+o(1)}$ of these can satisfy $x_1y_2 = x_2y_1$. 
    Indeed, there are $O(S^2)$ solutions with $x_1 y_2 = 0$, and $O(S^2)$ other choices for $x_1$ and $y_2$.
    For each such choice, there are only $S^{o(1)}$ ways to pick $x_2$ as a divisor of $x_1 y_2$ (\Cref{thm:div}), and $y_1$ is determined.

    Hence, in total, the images of non-collinear triples are collinear with probability at most 
    \begin{equation*}
        \frac{S^{2+o(1)}}{M^4} \le \frac{d^2U^2}{M^{2-o(1)}} \le \frac{(dU)^{o(1)}}{n^{3+2\delta - o(1)}}.
    \end{equation*}
    By a union bound over $n^3$ triples, the reduction fails with probability at most $n^{-2\delta+o(1)}$.
\end{proof}

\begin{proof}[Proof of \Cref{thm:main-small-universe}]
    We proceed as in the proof of \Cref{thm:main-v2}, with the same choice of $d = d(n)$, but replace \Cref{lem:coll-high-dim-to-2d} by \Cref{lem:random-projection}.
    Before the projection, we have $N \coloneqq n^{o(1)}$ instances of \Coll{k} in universe $[U]^{d+1}$, where $U = \lceil k n^{c/d} \rceil = n^{o(1)}$ and $d \le \log n$.
    We project each of them using \Cref{lem:random-projection} with $\delta = \delta(n) = o(1)$ tending to zero slowly enough that $N \cdot n^{-2\delta + o(1)} = o(1)$.
    Then, the resulting instances have universe $[O(d^2 U^2 n^{3/2+\delta})]^2 = [n^{3/2+o(1)}]^2$.
    
    To boost the success probability, we project each instance $O(\log n)$ times independently and take the majority of the answers.
    By a Chernoff bound, the majority is correct for a fixed instance with high probability.
    By a union bound over the $n^{o(1)} \le n$ instances, all answers are correct with high probability.
\end{proof}

\section{Subquadratic Algorithm for Small-Universe 3-Coll}\label{sec:3coll}

In this section, we prove \Cref{thm:3coll}, that is, we develop the subquadratic algorithm for \Coll{3} in universe $[n^c]^2$ for $c < 3/2$.
First, we introduce some notation and facts to deal with points and lines on the integer grid (\Cref{sec:geom-prelims}).
Next, we present the algorithm, via reduction to 3SUM (\Cref{sec:3coll-reduction}),
except for the proof of an important decomposition theorem, which we prove in \Cref{sec:structure}.

\subsection{Integer Geometry}\label{sec:geom-prelims}

For distinct $p, q \in \mathbb{Z}^2$, let
\[
    \gcd(p, q) \coloneqq \gcd\bigl(|p_x - q_x|,\, |p_y - q_y|\bigr).
\]
For $v \in \Intpos$, we write $p \equiv q \pmod v$ if $v$ divides both $p_x - q_x$ and $p_y - q_y$, i.e., if $p = q$ or $v \mid \gcd(p, q)$.

To compute point-line incidences we use the algorithmic version of the well-known Szemer\'edi--Trotter theorem~\cite{SzemerediT83}: It states that $n$ points and $m$ lines in the plane have at most $O(n^{2/3}m^{2/3} + n + m)$ total incidences.
Chan and Zheng show how to enumerate all of them in nearly the same time~\cite{ChanZ24}, removing a $2^{O(\log^* (n+m))}$ factor from a long-standing best-known algorithm due to Matou{\v{s}}ek~\cite{Matousek93}.
\begin{theorem}[Point-line incidence enumeration \cite{ChanZ24}]\label{thm:inc}
    Given $n$ points and $m$ lines in the plane, we can enumerate all pairs $(p, \ell)$ such that the point $p$ lies on the line $\ell$ in time
    \begin{equation*}
        O(n^{2/3} m^{2/3} + n\log m + m\log n).
    \end{equation*}
\end{theorem}

\subsection{Reduction to 3SUM}\label{sec:3coll-reduction}

Our algorithm builds on the following decomposition theorem. We defer its proof to \Cref{sec:structure} and first show how to apply it.

\begin{theorem}[Decomposition]\label{thm:structure}
    Let $0 < c < 3/2$ and $0 < \alpha \le 1$ be constants.
    Given a set $P\subseteq[U]^{2}$ of $n$ points for $U \coloneqq \lfloor n^c\rfloor$, in time $n^{2-\Omega((3/2-c)\cdot \alpha^{2})}$ one can either find three collinear points in $P$, or compute 
        \begin{itemize}
            \item a set $G \subseteq \{1, \ldots, U\}$ of integers with $|G| \le O(n^\alpha)$, and
            \item a set $E$ of unordered pairs of points of $P$ with $|E| \le n^{2 - \Omega((3/2-c)\cdot \alpha^{2})}$, 
        \end{itemize}
    such that every pair of distinct points $p,q\in P$ satisfies $\{p,q\}\in E$ or $\gcd(p,q)\in G$.
\end{theorem}

After applying \Cref{thm:structure}, we are left with only two types of what a triple of collinear points $p$, $q$, $r$ could look like:
\begin{enumerate}
    \item at least one pair $\{s,t\} \in \{\{p,q\}, \{q,r\}, \{p,r\}\}$ is explicitly listed in $E$, or
    \item for all three pairs $\{s,t\} \in \{\{p,q\}, \{q,r\}, \{p,r\}\}$, their gcd satisfies $\gcd(s,t) \in G$.
\end{enumerate}

We deal with both types of solutions separately. Solutions of type 2 can be solved via a relatively straight-forward reduction to 3SUM. Solutions of type 1 are even simpler: We detect them by testing one instance of point-line incidences.

\begin{lemma}[Type 1 solutions]\label{lem:exceptional}
    Given a set of $n$ points $P$ and a set $E$ of unordered pairs of distinct points, one can decide if there is a collinear triple $p, q, r \in P$ with $\{p, q\} \in E$ in time $\tilde O(n^{2/3} |E|^{2/3} + n + |E|)$.
\end{lemma}
\begin{proof}
    Simply construct a line through every pair $\{p,q\} \in E$, yielding a set of at most $|E|$ distinct lines.
    Now apply the point-line incidence test with the Szemer\'edi--Trotter bound (\Cref{thm:inc}) to enumerate for each such line all points in $P$ that lie on it.
    If there is a line with at least three distinct points, we found a collinear triple; otherwise, none exists.
    The running time immediately follows from \Cref{thm:inc}.
\end{proof}

\begin{lemma}[Type 2 solutions]\label{lem:palette}
    Suppose that 3SUM is in time $T(n)$. Let $P$ be a set of $n$ points and $G\subseteq \{1, \ldots, U\}$ be a set.
    There is an algorithm that detects a collinear triple in $P$, if there exists one with $\gcd(p,q), \gcd(q,r), \gcd(p,r) \in G$. The algorithm runs in time $\tilde O(|G|^2 \cdot T(n))$.
\end{lemma}
\begin{proof}
    We start by a color-coding step to turn $P$ into three sets $P_0$, $P_1$, and $P_2$ where we need to decide if there is a collinear triple $(p_0, p_1, p_2)$ with $p_0 \in P_0$, $p_1 \in P_1$, and $p_2 \in P_2$.
    Using standard color-coding techniques~\cite{AlonYZ95}, this is possible deterministically with only a factor of $O(\log n)$ overhead.

    Then, for each instance $(P_0, P_1, P_2)$, we iterate over all pairs $a, b \in G$ and run the 3SUM algorithm on the instance
    \begin{equation*}
        A  \coloneqq  \{ a  p : p \in P_0\}, \quad B  \coloneqq  \{ -(a+b)  p : p \in P_1\}, \quad C  \coloneqq  \{ b  p : p \in P_2\}.
    \end{equation*}
    Finally, we output yes if and only if any instance contains a 3SUM solution.

    \subparagraph*{Correctness.}
    Suppose there is a 3SUM solution in some instance, that is, $a,b \in G$ and distinct $p_0, p_1, p_2 \in P$ with 
    \begin{equation*}
        ap_0 + bp_2 = (a+b)p_1.
    \end{equation*}
    Then, the points are clearly collinear, as we can rewrite the equation as $p_0 = p_1 + (b/a)(p_1 - p_2)$.

    On the other hand, consider distinct collinear points $p_0, p_1, p_2 \in P$ with pairwise gcds in $G$, ordered such that $p_1$ lies between $p_0$ and $p_2$.
    Denote their gcds by $b \coloneqq \gcd(p_0, p_1)$ and $a \coloneqq \gcd(p_1, p_2)$.
    Since the points are collinear, we must have 
    \begin{equation*}
        s(p_1 - p_0) = t(p_2 - p_1)
    \end{equation*}
    for some positive integers $s,t \in \Intpos$.
    The gcd of the coordinates of the left-hand side is $sb$; similarly, for the right-hand side it is $ta$.
    Therefore, we get $s/t = a/b$ and 
    \begin{equation*}
        a(p_1 - p_0) = b(p_2 - p_1).
    \end{equation*}
    Rearranging gives $ap_0 + bp_2 = (a+b)p_1$, so there is a 3SUM solution in the corresponding instance.
\end{proof}

\begin{proof}[Proof of~\Cref{thm:3coll}]
    Let $\alpha=\epsilon/4$, and apply the decomposition theorem (\Cref{thm:structure}). If it detects three collinear points, we are done.
    Otherwise we apply \Cref{lem:exceptional} to $E$ and \Cref{lem:palette} to $G$, and report a collinear triple if one of them detects one.

    As argued before, after applying the decomposition theorem, every solution either belongs to type 1 or type 2, and the algorithm is correct.
     
    \subparagraph*{Running Time.}
    Applying \Cref{thm:structure} takes time $n^{2-\Omega((3/2-c)\cdot\alpha^{2})}$, and the same bound holds for $|E|$.
    Hence, \Cref{lem:exceptional} takes time $\tilde O(n^{2/3}|E|^{2/3}+|E|+n)$, which is again $n^{2-\Omega((3/2-c)\cdot\alpha^{2})}$.
    Since $|G|=O(n^{\epsilon/4})$, \Cref{lem:palette} takes time $\tilde O(n^{\epsilon/2}) \cdot T(n) \le O(n^{\epsilon}) \cdot T(n)$.
    The total time is therefore
    \begin{equation*}
        O(n^\epsilon) \cdot T(n) + n^{2-\Omega(\epsilon^2(3/2-c))}.\qedhere
    \end{equation*}
\end{proof}

\section{Proof of the Decomposition Theorem}\label{sec:structure} 

In this section, we prove the decomposition theorem (\Cref{thm:structure}) for the algorithm from \Cref{sec:3coll}.
First, we give the algorithm that computes the sets $G$ and $E$ in the theorem (\Cref{sec:structure-algo}).
In the remaining two subsections, we show that $E$ is small (and hence the algorithm fast).
We require an introduction to and some facts about polynomial curves, among them the Bombieri--Pila bound (\Cref{sec:poly}).
Finally, we apply the theory about polynomials to fill in the missing piece to prove the theorem (\Cref{sec:light-gcd}).

\subsection{Algorithm for the Decomposition Theorem}\label{sec:structure-algo}

Notice that any integer $v \in \Intpos$ partitions the set of points into $v^2$ classes $\{P_{i,j}^{(v)}\}_{i,j \in [v]}$ modulo $v$, defined as $P_{i,j}^{(v)} \coloneqq \{p \in P : p \equiv (i,j) \pmod v\}$.
We work with the following definition.
Fix a constant $\theta \in (0, 1]$. We say that an integer $v \in \Intpos$ is \emph{$\theta$-heavy} if some class modulo $v$ contains at least $n^{1-\theta}$ points of $P$. Otherwise, we call $v$ \emph{$\theta$-light}.
Notice that every divisor of a $\theta$-heavy integer is also $\theta$-heavy. Likewise, every multiple of a $\theta$-light integer is also $\theta$-light.

In the proof of \Cref{thm:structure}, we pick the set $G$ to be all $\theta$-heavy integers up to some threshold $t$.
We show that all pairs of points that need to be enumerated in $E$ can either be directly listed, or must have a gcd that is $\theta$-light.
Finally, we apply the following lemma, whose proof relies on polynomial curves. We defer it to \Cref{sec:light-gcd}.

\begin{lemma}[Few pairs have a $\theta$-light gcd]\label{lem:light}
    Let $\theta, \gamma \in (0, 1]$ be constants.
    Let $P \subseteq [U]^2$ be a set of $n$ points for $U \le n^{2-2\gamma}$ and assume that every line contains at most $n^{1-\gamma}$ points of $P$.
    Then, the number of pairs $(p, q) \in P^2$ for which $\gcd(p,q)$ is $\theta$-light is at most $n^{2-\Omega(\gamma\theta^2)}$.
\end{lemma}

Before we prove \Cref{lem:light}, we show how to use it to prove the decomposition theorem.
\begin{proof}[Proof of \Cref{thm:structure}]
    Let $\theta \coloneqq \alpha / 3$ be the constant for which we distinguish $\theta$-heavy and $\theta$-light integers.
    Additionally, let $\gamma \coloneqq 1 - 2c/3 \in (0,1)$ and let $t \coloneqq \lfloor n^{1-\gamma} \rfloor$.
    We handle pairs of points with gcd at most $t$ and gcd greater than $t$ separately.
    Intuitively, for integers at most $t$, we can afford to construct all classes modulo every $v \le t$ explicitly.
    On the other hand, the number of directions that lead to a gcd greater than $t$ is bounded and we can explicitly list these vectors.

    \subparagraph*{Pairs with gcd greater than $\bm t$.}
    Consider distinct points $p, q \in P$ with $\gcd(p, q) > t$.
    The line through $p$ and $q$ is parallel to the integer vector $u \coloneqq (q - p)/\gcd(p, q)$. Since $p, q \in [U]^2$, this vector satisfies
    \[
        \|u\|_\infty = \frac{\|q - p\|_\infty}{\gcd(p, q)} \le \frac{U}{t}.
    \]
    Hence, every pair with gcd greater than $t$ lies on a line parallel to one of the directions
    \[
        \mathcal{D} \coloneqq \{u \in \mathbb{Z}^2 : 0 < \|u\|_\infty \le U/t\}.
    \]

    For every $u \in \mathcal{D}$, we sort the points $p \in P$ by the cross product $u \times p \coloneqq u_xp_y - p_xu_y$.
    Recall that $u \times p = 0$ if and only if $u$ and $p$ are parallel.
    In particular, two points have the same cross product value if and only if the line through them is parallel to $u$.
    Hence, if three points have the same value for some $u$, they are collinear; we output them and stop.
    Otherwise, let $E$ be the set of all pairs $\{p, q\}$ with $u \times p = u \times q$ for some such $u$.

    This way, we clearly take care of all pairs of points with gcd greater than $t$.
    Furthermore, the set $\mathcal D$ contains $O(U^2/t^2)$ vectors and
    for each such vector, we add only $O(n)$ pairs to $E$, since we otherwise stop with a collinear triple.
    The running time and the number of pairs added to $E$ is bounded by
    \begin{equation*}
        \tilde O\Bigg(\frac{nU^2}{t^2}\Bigg) = \tilde O\big(n^{1+2c-2+2\gamma}\big) \le \tilde O\big(n^{2-\gamma}\big).
    \end{equation*}

    \subparagraph*{Pairs with gcd at most $\bm t$.}
    We iterate over every $v \in \{1, \ldots, t\}$ and compute the classes modulo $v$.
    Let $G$ be the set of all $\theta$-heavy $v \in \{1, \ldots, t\}$ (so all $v$ where there is a class $P_{i,j}^{(v)} \subseteq P$ modulo $v$ of size $|P_{i,j}^{(v)}| \ge n^{1-\theta}$).
    Now, add to $E$ all pairs $\{p, q\}$ with $p \equiv q \pmod v$ for some $\theta$-light $v \in \{1, \ldots, t\}$.
    Finally, we output $G$ and $E$.

    Consider distinct points $p, q \in P$ with $\gcd(p, q) \le t$.
    By definition, $p \equiv q \pmod{\gcd(p,q)}$, so $p$ and $q$ lie in a common class modulo $\gcd(p,q)$.
    Hence, they are covered by $G$ or $E$.
    It remains to bound the size of $G$ and $E$, which also allows us to bound the running time of this step.

    For each $v \in G$, there is some class modulo $v$ that contains at least $n^{1-\theta}$ points.
    Therefore, at least $n^{2-2\theta}$ pairs of points lie in the same class modulo $v$.
    Whenever a pair of points $\{p,q\}$ lies in the same class modulo $v$, we have $v \mid \gcd(p,q)$.
    Since $\gcd(p,q) \in \{1, \ldots, U\}$ can have at most $U^{o(1)} = n^{o(1)}$ divisors~(\Cref{thm:div}), every pair $\{p,q\}$ of distinct points can only be in the same class for $n^{o(1)}$ choices of $v$.
    Thus, we can bound the size of $G$ by 
    \begin{equation*}
        |G| \le \frac{n^{2+o(1)}}{n^{2-2\theta}} = n^{2\theta + o(1)} \le O(n^{\alpha}).
    \end{equation*}

    Next, we bound the number of pairs $\{p,q\}$ added to $E$ in this step.
    Consider some such pair $\{p,q\}$ and since $v \mid \gcd(p,q)$ for some $\theta$-light $v$, we know that $\gcd(p,q)$ must be $\theta$-light as well.
    We aim to bound them using \Cref{lem:light}.
    To verify the condition that no line contains more than $n^{1-\gamma}$ points, consider a line with primitive direction $u$, that is, $\gcd(u_x, u_y) = 1$.
    We may assume that $\|u\|_\infty > U/t$, since otherwise that line would have been detected in the previous step.
    However, any such line can contain at most $U / \|u\|_\infty < t \le n^{1-\gamma}$ points in $[U]^2$ (as otherwise $u$ would not be primitive).
    Moreover, $U \le n^c \le n^{2-2\gamma}$ and we can safely apply \Cref{lem:light}, which bounds the number of pairs added to $E$ in this step by
    \begin{equation*}
        n^{2 - \Omega(\gamma\theta^2)} = n^{2-\Omega((3/2-c)\cdot\alpha^2)}.
    \end{equation*}

    \subparagraph*{Running time.}
    First, handling all pairs with gcd greater than $t$ takes time $\tilde O(n^{2-\gamma})$, as shown above.
    Second, computing the classes modulo every $v \in \{1, \ldots, t\}$ by sorting takes time $\tilde O(n)$ per $v$, and thus $\tilde O(nt) \le \tilde O(n^{2-\gamma})$ in total.
    Third, listing all pairs inside the classes modulo every $\theta$-light $v \le t$ takes time $n^{2 - \Omega(\gamma\theta^2) + o(1)}$ (again using the fact that every pair is in the same class at most $n^{o(1)}$ times).
    Overall, the running time is
    \begin{equation*}
        \tilde O\big(n^{2-\gamma} + n^{2-\Omega(\gamma\theta^2) + o(1)}\big) = n^{2-\Omega(\gamma\theta^2)} = n^{2-\Omega((3/2-c)\cdot\alpha^2)}.\qedhere
    \end{equation*}
\end{proof}

\subsection{Polynomial Curves}\label{sec:poly}

In the next section, we work with bivariate polynomials in the plane.
Such a polynomial $F$ is a finite sum $F(x,y) \coloneqq \sum c_{i,j}x^iy^j$ with real coefficients $c_{i,j} \in \mathbb{R}$. Denote the set of all such polynomials by $\mathbb{R}[x,y]$.
The \emph{degree} of $F$ is the largest value of $i+j$ with $c_{i,j} \ne 0$.
The \emph{zeros} of $F$ are the points $(x,y)$ with $F(x,y) = 0$.
A non-constant polynomial is called \emph{irreducible} if it cannot be written as the product of two non-constant polynomials.
It is easy to see that a non-constant polynomial $F$ of degree $d$ can be written as a product of at most $d$ irreducible polynomials. The zeros of $F$ are exactly the union of the zeros of the factors.

We work with the following immediate corollary of the Bombieri--Pila theorem (\Cref{thm:bp}) for not necessarily irreducible polynomials of any degree.

\begin{corollary}\label{cor:zeros}
    Let $F\in\mathbb{R}[x,y]$ be a nonzero polynomial of constant degree $d$. Then, the (integer) zeros of $F$ in $[U]^2$ are contained in the union of at most $d$ lines and a set of $U^{1/2+o(1)}$ points.
\end{corollary}
\begin{proof}
    If $F$ is nonzero of degree $0$, there are no zeros.
    Otherwise, factor $F$ into at most $d$ irreducible polynomials over $\mathbb{R}$. The zero set of a factor of degree one is a line.
    By Bombieri--Pila (\Cref{thm:bp}) each of the other factors has $U^{1/2+o(1)}$ zeros in $[U]^2$.
\end{proof}

Finally, we need polynomials with integer coefficients. Denote the set of these by $\mathbb{Z}[x,y]$.
A simple pigeonhole argument shows that we can find such a polynomial that has given points as zeros, while its coefficients and values remain small.
This fact is also known as Siegel's lemma~\cite{Siegel29} (see also \cite[Section~2.9]{BombieriG06}), we provide a quick proof for our setting.

\begin{lemma}[Small polynomial through given points]\label{lem:poly}
    Let $U \ge 2$, and let $p_1, \ldots, p_k \in [U]^2$.
    Then, there is a nonzero polynomial $F \in \mathbb{Z}[x, y]$ of degree $O(\sqrt{k})$ such that $F(p_i) = 0$ for all $i$ and $|F(q)| \le U^{O(\sqrt{k})}$ for all $q \in [U]^2$.
\end{lemma}
\begin{proof}
    The proof is a simple pigeonhole argument. Let $d \coloneqq \lceil \sqrt{2k}\rceil$ and consider the set of polynomials
    \[
        \mathcal{F}\ \coloneqq\ \Bigl\{ \sum_{0 \le i,j < d} c_{i,j}\,x^iy^j \;:\; c_{i,j} \in [U^{6d}] \text{ for all $i,j \in [d]$} \Bigr\}\ \subseteq\ \mathbb{Z}[x,y].
    \]
    Every polynomial in $\mathcal{F}$ has degree at most $O(\sqrt{k})$. Since there are $d^2$ terms, we have $|\mathcal{F}| = (U^{6d})^{d^2} = U^{6d^3}$.

    Let $G \in \mathcal{F}$ and $q \in [U]^2$. Since each monomial $x^iy^j$ takes a value in $[U^{2d}]$ at $q$, we obtain
    $0 \le G(q) < d^2U^{6d}U^{2d} \le U^{10d}$.
    In particular, the values of $G$ at $p_1, \ldots, p_k$ form a vector
    \[
        \bigl(G(p_1), \ldots, G(p_k)\bigr)\ \in\ [U^{10d}]^k,
    \]
    and there are only $U^{10dk} \le U^{5d^3}$ such vectors, as $k \le d^2/2$.
    Since $U^{5d^3} < U^{6d^3} = |\mathcal{F}|$, we can conclude that there must be two distinct polynomials $F_1 \ne F_2$ in $\mathcal{F}$ with the same vector.
    Therefore, $F \coloneqq F_1 - F_2$ is a nonzero polynomial of degree at most $O(\sqrt{k})$ that has all $p_i$ as zeros.
    Finally, for every $q \in [U]^2$, both $F_1(q)$ and $F_2(q)$ lie in $[U^{10d}]$, so $|F(q)| < U^{O(\sqrt{k})}$.
\end{proof}

\subsection{Few Pairs Have a Light gcd}\label{sec:light-gcd}

It remains to prove the upper bound on the number of $\theta$-light pairs (\Cref{lem:light}).

\begin{proof}[Proof of \Cref{lem:light}]
    Consider an (undirected) graph $H$ with vertex set $P$, where two vertices $p,q \in P$ are adjacent if $\gcd(p,q)$ is $\theta$-light.
    We label each edge $\{p,q\}$ with the value $\gcd(p,q)$.
    Define constants 
    \begin{equation*}
        r \coloneqq \Bigg\lceil\frac{C}{\theta^2}\Bigg\rceil \quad \text{and}\quad \beta \coloneqq \frac{\gamma}{4r},
    \end{equation*}
    for a sufficiently large constant $C$.
    In this language, our goal is to show that $H$ has less than $n^{2-\beta} = n^{2-\Omega(\gamma\theta^2)}$ edges, so
    suppose for the sake of contradiction that it has at least $n^{2-\beta}$ edges.

    We call a tuple $(q, p_1, \ldots, p_r)$ of vertices where $q$ is adjacent to every $p_i$ a \emph{star with center $q$} (where the $p_i$ do not need to be distinct).
    The weight of the star is the least common multiple of the labels of all edges $\{q,p_1\}, \ldots, \{q, p_r\}$.
    Let $W \coloneqq n^{\theta r/2}$ be a weight threshold.
    First, we prove that there must be many stars of weight at least $W$ in $H$.
    Later, we use this fact to construct a polynomial with too many zeros within our integer universe, which will be the contradiction.

    \subparagraph*{Many stars of weight at least $\bm W$.}
    First, notice that because there are at least $n^{2-\beta}$ edges in $H$, there must be at least $n^{1-\beta}$ vertices of degree at least $n^{1-\beta}$.
    Every such vertex is the center of $n^{(1-\beta)r}$ stars.
    Therefore, the total number of stars is at least 
    \begin{equation*}
        n^{1-\beta} \cdot n^{(1-\beta)r} = n^{(1-\beta)(r+1)} \ge n^{r+1 - \beta - \gamma/4} \ge n^{r+1 - \gamma/2}.
    \end{equation*}

    Now, fix a center $q$ and consider how many stars of weight $\ell \in \{1, \ldots, W-1\}$ there can be.
    Since each edge label in the star needs to divide $\ell$, there are at most $n^{o(1)}$ choices for a label on a star edge (using the bound on the number of divisors, \Cref{thm:div}).
    Here, we can use the property that edge labels are $\theta$-light:
    Any edge $\{q, p_i\}$ means that $p_i$ must lie in the same class as $q$ modulo $\gcd(q, p_i)$.
    Since $\gcd(q, p_i)$ is $\theta$-light, $q$ can have at most $n^{1-\theta}$ neighbors labeled with $\gcd(q,p_i)$.
    By summing over all centers $q$, weights $\ell$, divisors of $\ell$, and possible neighborhood choices, this allows us to upper bound the number of stars of weight less than $W$ by
    \begin{equation*}
        n \cdot n^{\theta r/2} \cdot n^{o(1)} \cdot n^{(1-\theta)r} = n^{r + 1 - \theta r/2 + o(1)}.
    \end{equation*}
    For a sufficiently large choice of $r = \Theta(1/\theta^2)$, this becomes $O(n^r) \ll n^{r + 1 - \gamma/2}$. 
    Therefore, we can conclude that there must be $\Omega(n^{r + 1 - \gamma/2})$ stars of weight at least $W$.

    \subparagraph*{Polynomial with many zeros.}
    Note that since there are only $n^r$ possible $r$-tuples, but $\Omega(n^{r + 1 - \gamma/2})$ stars of weight at least $W$, there must be some tuple $(p_1, \ldots, p_r)$ that forms a star with at least $\Omega(n^{1-\gamma/2})$ centers.
    Let $Q$ denote the set of these centers.
    Let $F \in \mathbb{Z}[x,y]$ be a nonzero polynomial with all $p_i$'s as zeros, which exists by \Cref{lem:poly}.
    We first prove that $F$ must have all centers in $Q$ as zeros as well.

    Let $q \in Q$ and write $g_i \coloneqq \gcd(q,p_i)$ for the edge label of $\{q, p_i\}$.
    Since $q \equiv p_i \pmod{g_i}$, we have $0 = F(p_i) \equiv F(q) \pmod{g_i}$ for every $i$.
    Therefore, $F(q)$ is divisible by 
    \begin{equation*}
        \lcm(g_1, \ldots, g_r) \ge W = n^{\theta r /2}.
    \end{equation*}
    On the other hand, by \Cref{lem:poly} and $U \le n^2$, we have 
    \begin{equation*}
        |F(q)| \le U^{O(\sqrt{r})} \le n^{O(\sqrt{r})} < n^{\theta r /2},
    \end{equation*}
    where the last inequality follows since we can choose $r$ sufficiently large.
    Thus, since $F(q)$ is divisible by a number strictly greater than $F(q)$, it must be $F(q) = 0$.
    In total, $F$ must have at least $|Q| \ge \Omega(n^{1-\gamma/2})$ zeros in $P$.

    \subparagraph*{Contradiction by Bombieri--Pila.}
    However, now we can apply the Bombieri--Pila bound, which proves that $F$ cannot have this many zeros.
    Indeed, by \Cref{cor:zeros}, the zeros of $F$ in $[U]^2$ must lie on $O(1)$ lines and $O(U^{1/2 + o(1)})$ points.
    Since each line contains at most $n^{1-\gamma}$ points of $P$, the number of zeros of $F$ in $P$ is at most 
    \begin{equation*}
        O(n^{1-\gamma} + U^{1/2 + o(1)}) \le O(n^{1 - \gamma} + n^{(1/2 + o(1))(2 - 2\gamma)}) \le n^{1-\gamma + o(1)}.
    \end{equation*}
    This upper bound is less than the $\Omega(n^{1-\gamma/2})$ zeros we constructed before, a contradiction.
\end{proof}

\bibliography{main}

\end{document}